\documentclass{article}
\usepackage{spconf,amsmath,amsfonts,graphicx}
\usepackage[utf8]{inputenc}
\usepackage[T1]{fontenc}
\usepackage[english]{babel}
\usepackage{array}
\usepackage{booktabs}
\usepackage{multirow}
\usepackage{xurl}
\usepackage{hyperref}

\hypersetup{hidelinks}
\newcommand{\SCOREQ}{SCOREQ-ref}
\newcommand{\ABox}{ABox~CE}

\title{Baseline Systems for the Second Low-Resource Audio Codec Challenge
  (LRAC~2.0)}
\name{Yusuf Ziya Isik, Rafa\l{} \L{}aganowski, Daniel Arismendi}
\address{Collaboration AI, Cisco Systems, Inc.}

\begin{document}
\maketitle

\begin{abstract}
The Low-Resource Audio Codec (LRAC) Challenge studies speech codecs that
operate under simultaneous constraints on bitrate, compute, and latency. This
paper describes the official baseline systems for the second edition of the
challenge, LRAC~2.0. Both tracks address transparent coding at 24~kHz; Track~2
adds a 1.5-million-parameter cap and a memory-bandwidth penalty. The systems
adapt and extend VoCodec, one of the strongest entries in the first LRAC
Challenge, by using a time--frequency encoder and decoder, bounded causal
self-attention with rotary position embeddings, and a 24-layer DAC-style
residual vector quantizer. We document the training data, architecture,
losses, optimization, bitrate modes, resource accounting, checkpoint
selection, and evaluation procedure. Extended analyses examine how the
distribution of bitrate modes during training affects the balance between
1-kbps quality and higher-rate performance, how input level affects the codec
transfer function and latent representation, and how successive RVQ operating
points affect decoded audio. The recipes, analytical model-design sheets, and
trained checkpoints are publicly available.
\end{abstract}


\section{Introduction}
\label{sec:introduction}

The Low-Resource Audio Codec (LRAC) Challenge promotes practical speech coding
for resource-constrained communication devices. Its systems must jointly
address perceptual quality, low bitrate, low computational complexity, and low
algorithmic and buffering latency. The inaugural LRAC Challenge was held in
2025~\cite{lrac2025challenge}. It contained a transparency track, in which a
codec aimed to preserve the perceptual transparency of input speech, and an
enhancement track, in which coding was explicitly combined with denoising and
dereverberation. The first-edition baselines were causal waveform-domain
convolutional codecs with residual vector quantization
(RVQ)~\cite{lrac2025baseline}. Their data-preparation recipe and ESPnet-based
implementation remain publicly available~\cite{lracdatarepo,lrac2025code}.

LRAC~2.0 retains the emphasis on low-resource, real-time operation but changes
both the operating points and the role of its second track. Track~1 is the
\emph{Transparency} track. Track~2 is the \emph{Memory-Efficient
Transparency} track. Both seek to preserve the perceptual transparency of
input speech, while Track~2 additionally imposes a hard parameter cap and
incorporates theoretical memory bandwidth into the ranking. Speech enhancement
is permitted in both tracks, but the degradation-based listening evaluation is
not designed to reward noise or reverberation suppression. Speech distortion
or annoying residual noise may be penalized by listeners. Both tracks
require mono 24-kHz input and output, a constant-rate system that can operate
under the 1, 6, 12, 24, and 32~kbps caps, total latency no greater than 30~ms,
receive-side compute no greater than 300~MFLOPS, and total compute no greater
than 700~MFLOPS. There is no separate transmit-side compute cap: transmit
compute is bounded only by 700~MFLOPS minus the receive-side compute.
Track~2 additionally
limits the model to 1.5 million parameters and applies an additive
memory-bandwidth penalty~\cite{lrac2026rules,bandwidthpenalty}.

The 2026 training-data release is also broader than its predecessor. The
official curated speech subset grows from approximately 700 to 1,200 hours,
from four to 12 aggregated language categories, and from less than 25\% to
approximately 65\% non-English speech~\cite{lrac2026datasets}. The five
bitrate caps, a common low-resource compute and latency envelope for both
tracks, substantially expanded language coverage, and new Track~2 constraints
together make the second edition a different design problem from LRAC~1.0.

The baseline systems serve four purposes. First, they demonstrate a complete
codec implementation that satisfies the rules. Second, they provide a
reproducible benchmark and a quality reference point for participants. Third,
they lower the barrier to entry by releasing code and trained weights.
Finally, they demonstrate the required documentation: an entry paper and
analytical model-design spreadsheets with layer-by-layer calculations of field
of view, compute, latency, and, for Track~2, memory bandwidth.

Instead of incrementally tuning the first-edition convolutional baselines,
we adopt VoCodec~\cite{vocodec}, a strong LRAC~2025 entry based on a
time--frequency Vocos-style backbone, as the architectural basis and adapt it
to the new challenge. VoCodec ranked fourth overall in the first transparency
track and obtained the highest clean-speech MUSHRA scores: 65.20 at 1~kbps and
89.19 at 6~kbps. The new baselines extend its six-layer, 1/6-kbps design to the
LRAC~2.0 operating points, add explicitly bounded streaming attention and rotary
position embeddings (RoPE), and adjust the model dimensions to accommodate the
deeper RVQ under the common compute budget and, for Track~2, the new parameter
limit. The following sections describe the data, model, training, resource
accounting, and evaluation results. We then study bitrate sampling, input-level
sensitivity, and decoder-aware RVQ contributions of the published Track~1
model. Sections~\ref{sec:data}--\ref{sec:results} form a self-contained system
description and illustrate the information expected in an LRAC entry paper.
The analyses in Section~\ref{sec:analysis} and the supplementary appendices go
beyond that minimum reporting requirement; participants are not required to
reproduce this extended diagnostic study.

\section{Datasets and Augmentations}
\label{sec:data}

\subsection{Permitted sources and the curated subset}

Training, validation, and hyperparameter selection are restricted to the
challenge-designated sources. Table~\ref{tab:data-sources} summarizes the
sources used by the official data-preparation pipeline. LRAC~2.0 carries forward the LRAC~1.0 speech selection and adds Mozilla Common Voice Scripted Speech and AISHELL-3. The challenge permits Common Voice release 26.0 or 27.0. These releases largely overlap and differ only through relatively small release-to-release changes; the baseline data were
prepared with release 26.0. The new material increases the amount of Mandarin
Chinese speech and adds broader multilingual coverage. The noise and room-impulse-response (RIR) source lists are unchanged from the
first edition.

\begin{table}[t]
  \caption{Sources prepared by the official LRAC~2.0 data pipeline.}
  \label{tab:data-sources}
  \centering
  \footnotesize
  \begin{tabular}{p{1.15cm}p{6.0cm}}
    \toprule
    Type & Source datasets \\
    \midrule
    Speech & LibriTTS~\cite{libritts}, VCTK~\cite{vctk},
      EARS~\cite{ears}, LibriVox/DNS5~\cite{dns5}, MLS~\cite{mls},
      GLOBE~\cite{globe}, Common Voice 26.0~\cite{commonvoice}, and
      AISHELL-3~\cite{aishell3} \\
    Noise & DNS5~\cite{dns5}, WHAM!~\cite{wham}, FSD50K~\cite{fsd50k}, and
      selected Free Music Archive material~\cite{fma} \\
    RIR & OpenSLR~28 (DNS5 version)/MOTUS~\cite{openslr28, motus} material prepared by the official
      pipeline  \\
    \bottomrule
  \end{tabular}
\end{table}

The official curation retains the LRAC~1.0 speech subset and applies quality
selection to the added sources using estimated signal-to-noise ratio,
reverberation, and effective bandwidth. Speaker identity, per-speaker
duration, and gender metadata or estimates are used to reduce domination by a
small number of speakers and to avoid a severe gender imbalance. Some quality
thresholds are deliberately relaxed for the added languages, trading a wider
range of recording conditions for greater multilingual representation. The
curated pool contains approximately 1,200 hours across 12 aggregated language
categories, with roughly 35\% English and 65\% non-English speech.
The challenge dataset page provides the complete language-duration and gender
charts~\cite{lrac2026datasets}; the effective hours actually supplied to the
baseline iterator are reported below.

The formatted training manifest used for both baselines contains 651,907
utterances and 1,098.44 hours. Most of the difference from the approximately
1,200-hour curated pool comes from enforcing speaker-disjoint validation:
when any utterance from an identified speaker is assigned to validation, all
other utterances from that speaker are excluded from training. Every retained
training utterance is at least three seconds long. Table~\ref{tab:effective-hours} reports the resulting duration by language after the fixed validation exclusions and all data-preparation filters.

\begin{table}[t]
  \caption{Effective training duration by language in the manifest supplied
  to the chunk iterator.}
  \label{tab:effective-hours}
  \centering
  \footnotesize
  \begin{tabular}{lr@{\hspace{0.75cm}}lr}
    \toprule
    Language & Hours & Language & Hours \\
    \midrule
    Arabic & 11.66 & Chinese & 139.92 \\
    English & 412.31 & French & 79.71 \\
    German & 117.56 & Italian & 41.19 \\
    Japanese & 101.87 & Persian & 18.98 \\
    Portuguese & 19.46 & Russian & 21.86 \\
    Spanish & 107.59 & Swahili & 26.35 \\
    \midrule
    \multicolumn{3}{r}{Total} & 1,098.44 \\
    \bottomrule
  \end{tabular}
\end{table}

\subsection{Reproducible preparation and splits}

The public LRAC~2.0 data-generation repository downloads the declared
upstream sources, applies checked-in curation and exclusion lists, resamples
audio to 24~kHz IEEE float32 WAV without gain normalization or limiting, and
writes JSONL manifests and ESPnet/Kaldi data directories~\cite{lracdatarepo}.
Both curated and uncurated training selections are supported. The baseline
uses the curated selection.

Training excludes all fixed validation and evaluation material. The frozen
validation split contains 5,500 speech clips across 22 dataset--language pairs
(250 clips per pair), 400 noise items, and 200 RIRs (100 items from each noise
or RIR source dataset). Speech is speaker-disjoint where speaker identities
are available. The remaining eligible curated speech forms the training set. The pipeline additionally publishes the LRAC~1.0 open test material, organized by clean, noisy, and
reverberant condition, and the now-public LRAC~1.0 official test material,
organized as clean, real-world, and simultaneous-talker sets. These two
previously released test collections are used only for the development
evaluation and analysis reported in Sections~\ref{sec:results}
and~\ref{sec:analysis}, not for training.

\subsection{Augmentation}

Both baselines are transparency codecs and are trained on the prepared speech
without additive-noise, RIR, or overlapping-talker augmentation. This choice
keeps the baseline recipe and training procedure simpler; it is not a claim
that augmentation is unhelpful. LRAC~1.0 experiments showed benefits
from noise, reverberation, and overlapping-talker augmentation, and the ESPnet
preprocessing framework used by the recipe can add these augmentations with
little implementation effort. Participants may use the permitted noise and
RIR sources to augment the permitted speech sources.

\begin{figure*}[t]
  \centering
  \includegraphics[width=\textwidth]{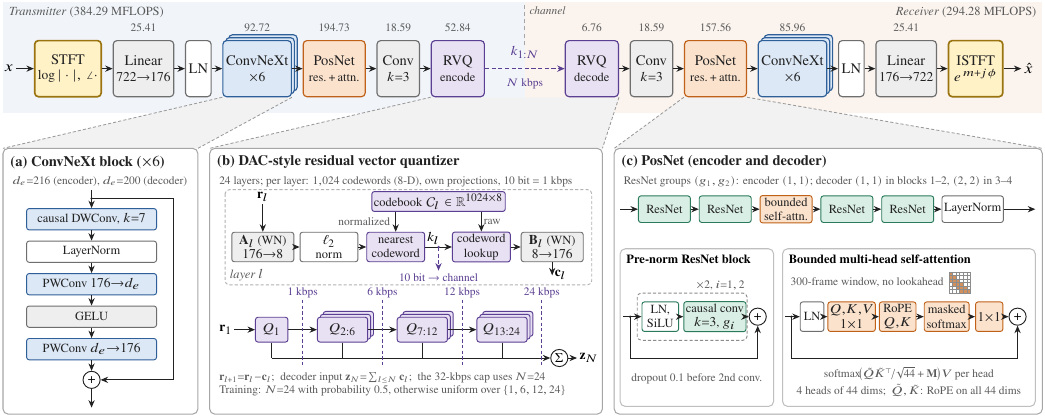}
  \caption{Track~1 baseline architecture. Top: transmit and receive paths for
  24-kHz audio at a 100-Hz frame rate. Gray numbers give each block's analytical
  compute in MFLOPS at the 24-kbps operating point~\cite{track1sheet}. LN denotes layer
  normalization; all temporal convolutions are causal. (a)~ConvNeXt block,
  repeated six times in the encoder and in the decoder. (b)~DAC-style RVQ: each of
  the 24 layers has its own weight-normalized (WN) $1{\times}1$ projections
  $\mathbf{A}_l$ and $\mathbf{B}_l$. Dashed lines mark the nested prefixes that
  give the native 1-, 6-, 12-, and 24-kbps operating points; the prefix length
  $N$ may change from frame to frame. (c)~PosNet module, used in the encoder and
  the decoder. Its attention window spans 300 frames, including the current
  frame. Track~2 uses the same topology with the settings in Table~\ref{tab:architecture}.}
  \label{fig:arch}
\end{figure*}

\section{Model Architectures}
\label{sec:model}

\subsection{VoCodec generator}

The generator is implemented in ESPnet~\cite{espnet} and follows the
time--frequency architecture of VoCodec~\cite{vocodec}. VoCodec itself builds
on Vocos~\cite{vocos}. A square-root Hann short-time Fourier transform (STFT)
processes 24-kHz waveforms using a 720-sample (30-ms) window and a 240-sample
(10-ms) hop. For each 100-Hz frame, the natural-log magnitude and wrapped
phase in $[-\pi,\pi]$ of the 361 complex frequency bins are concatenated and
projected to the model dimension and layer-normalized. Encoder-input
magnitudes are floored at
$10^{-7}$ before taking the natural logarithm. At the decoder output,
predicted log magnitudes are capped at $\log(100)$ before exponentiation and
overlap-add synthesis.

The encoder then applies six causal one-dimensional ConvNeXt
blocks~\cite{convnext}. Each block contains a kernel-7 depthwise temporal
convolution, channel normalization, and two pointwise projections separated
by a GELU nonlinearity, see Figure~\ref{fig:arch}(a). A PosNet module follows: 
four pre-normalized causal residual blocks with kernel-3 convolutions, SiLU 
nonlinearities, and dropout 0.1, with self-attention after the second 
block as shown in Figure~\ref{fig:arch}(c) and a final layer normalization. A final causal kernel-3 projection produces the latent sequence.

The decoder mirrors this structure in reverse order: a causal latent
projection, PosNet, six ConvNeXt blocks, output normalization, and a pointwise
projection to logarithmic magnitudes and phases. An inverse STFT reconstructs
the waveform. The two paths use the same model dimension but may use
different ConvNeXt expansion dimensions and PosNet group counts.

\begin{table}[t]
  \caption{Model settings for the two released baselines. PosNet group entries
  give the convolution groups for $(\mathrm{conv1},\mathrm{conv2})$.}
  \label{tab:architecture}
  \centering
  \footnotesize
  \begin{tabular}{p{4.3cm}rr}
    \toprule
    Setting & Track~1 & Track~2 \\
    \midrule
    Model dimension & 176 & 112 \\
    Encoder ConvNeXt expansion & 216 & 128 \\
    Decoder ConvNeXt expansion & 200 & 128 \\
    Encoder / decoder ConvNeXt blocks & 6 / 6 & 6 / 6 \\
    Attention heads & 4 & 4 \\
    Attention field of view / lookahead (frames) & 300 / 0 & 300 / 0 \\
    RoPE dimension per head & 44 & 28 \\
    Encoder PosNet groups, all four blocks & $(1,1)$ & $(1,1)$ \\
    Decoder PosNet groups, both tracks, blocks 1--4
      & \multicolumn{2}{c}{$(1,1),(1,1),(2,2),(2,2)$} \\
    RVQ layers / codebook entries & 24 / 1,024 & 24 / 1,024 \\
    Codebook dimension & 8 & 8 \\
    Native active-layer counts & 1, 6, 12, 24 & 1, 6, 12, 24 \\
    Quantizer dropout & 0.5 & 0.5 \\
    Trainable parameters & 3,179,362 & 1,478,626 \\
    \bottomrule
  \end{tabular}
\end{table}

The attention uses four heads, a bounded 300-frame field of view, and zero
lookahead. RoPE is applied to queries and keys so that position-dependent attention scores can
be formed without a fixed maximum absolute sequence length~\cite{rope}. The
finite window bounds runtime compute and key/value-cache memory for arbitrarily
long utterances. All temporal convolutions are causal.

The center-aligned STFT first buffers one 10-ms hop and then requires 10~ms of
future samples for analysis. Matching overlap-add synthesis requires one
additional frame, or 10~ms, to finalize an output hop. The model therefore
has 10~ms buffering latency and 20~ms algorithmic lookahead, for 30~ms total.
The three-second attention window is past context and does not add latency. 
Figure~\ref{fig:arch} shows the complete Track~1 signal path. 
Table~\ref{tab:architecture} gives the track-specific settings.

\subsection{DAC-style residual vector quantizer}

The latent sequence is compressed by a 24-layer DAC-style RVQ derived from the
factorized and normalized quantizer design of DAC~\cite{dac}. RVQ follows the
successive residual-coding principle used in SoundStream~\cite{soundstream},
and its codebook, commitment, and straight-through training terms follow the
VQ-VAE framework~\cite{vqvae}. Every layer
projects the model-dimensional residual into an 8-dimensional codebook space,
selects one of 1,024 entries, projects the selected embedding back to the model
dimension, and subtracts the correction before the next layer as shown in Figure~\ref{fig:arch}(b). Codebook embeddings are learned through an explicit codebook loss; the encoder path is
trained using a straight-through estimator and commitment loss. Lookup uses
L2-normalized encoder and codebook vectors, while reconstruction uses the
selected unnormalized embedding. Learned projections are separate for each
RVQ layer and use weight normalization.

At 100 frames/s, a 1,024-entry codebook transmits 10 bits per active layer and
therefore contributes exactly 1~kbps. Deterministic prefixes of 1, 6, 12, and
24 layers implement the four native operating rates. The 32-kbps challenge
cap is served by the 24-layer prefix, so its output and actual bitrate are the
same as the 24-kbps mode. Prefix selection can change from frame to frame while
using the same encoder, decoder, and nested RVQ stack.

\subsection{Differences from the published VoCodec}

The VoCodec paper specifies a 192-dimensional representation, a
216-dimensional encoder expansion, a decoder without the inverted ConvNeXt
expansion, a six-layer RVQ supporting 1 and 6~kbps, and grouped decoder
residual blocks~\cite{vocodec}. LRAC~2.0 requires four
native rates through 24~kbps under the same common compute budget. The Track~1
baseline therefore increases RVQ depth from six to 24 layers while reducing
the model dimension from 192 to 176. It retains the 216-dimensional encoder
expansion and, unlike published VoCodec, uses an expanded intermediate
dimension of 200 in the decoder. Track~2 further reduces the model
dimension to 112 and uses expansion 128 on both sides to remain below the
1.5-million-parameter cap. In both tracks the decoder residual-block groups
are $(1,1)$ in the first two blocks and $(2,2)$ in the last two, instead of
using group two throughout.

The published VoCodec assigns its full 30-ms latency budget to STFT/ISTFT
processing and specifies the remaining temporal layers as causal. Its
attention therefore has zero lookahead; this property comes from the published
architecture and is not a baseline-specific choice~\cite{vocodec}.

Several implementation details required explicit choices because they were
not fully specified in the published description: the baseline uses four
attention heads, a 300-frame attention field of view, and RoPE. Optimization choices are described in Section~\ref{sec:training}. These choices define our implementation of the
VoCodec-derived architecture; they are not asserted to match its unpublished
implementation exactly.

\section{Training and Model Selection}
\label{sec:training}

\subsection{Objectives}

The generator and quantizer are trained end-to-end with the following weighted
sum of five objectives:
\begin{equation}
  \mathcal{L}_{G} =
  15\mathcal{L}_{\mathrm{mel}} +
  2\mathcal{L}_{\mathrm{fm}} +
  2\mathcal{L}_{\mathrm{adv}} +
  \mathcal{L}_{\mathrm{code}} +
  0.25\mathcal{L}_{\mathrm{commit}}.
  \label{eq:generator-loss}
\end{equation}
The multi-scale mel-spectrogram reconstruction loss is the sum of seven L1
losses between natural-log mel magnitudes. FFT sizes are 32, 64, 128, 256,
512, 1024, and 2048; their hop sizes are 8, 16, 32, 64, 128, 256, and 512
samples, and they use 5, 10, 20, 40, 80, 160, and 320 mel bins,
respectively.

The adversarial and feature-matching losses use a five-scale complex-STFT
discriminator based on the EnCodec design~\cite{encodec}, with FFT sizes 128,
256, 512, 1024, and 2048 and hop sizes equal to one quarter of the
corresponding FFT size. Let $D_s$ denote the final output of discriminator
scale $s$, $x$ a reference waveform, and $\hat{x}$ its reconstruction. The
least-squares objectives~\cite{lsgan} are
\begin{equation}
\begin{aligned}
  \mathcal{L}_{\mathrm{adv}}
    &= \sum_s \operatorname{MSE}\!\left(D_s(\hat{x}),1\right), \\
  \mathcal{L}_{D}
    &= \sum_s \left[
      \operatorname{MSE}\!\left(D_s(x),1\right)
      + \operatorname{MSE}\!\left(D_s(\hat{x}),0\right)\right].
\end{aligned}
  \label{eq:adversarial-losses}
\end{equation}
Here $\operatorname{MSE}$ denotes the elementwise mean-squared error.
Feature matching follows neural vocoders such as MelGAN and
HiFi-GAN~\cite{melgan,hifigan}; its L1 terms are summed over all five
discriminators and all their feature layers, including their final outputs.
The coefficient 2 in Eq.~\eqref{eq:generator-loss} corresponds to VoCodec's
reported feature-matching weight 1 because the ESPnet implementation does not
include VoCodec's equation-level factor of two. Each of the five STFT sub-discriminators maps the two-channel real-and-imaginary STFT representation to 32 hidden channels and retains this width throughout. All convolutions except the input convolution use weight normalization. LeakyReLU nonlinearities with slope 0.2 follow each hidden convolution, and a final single-channel convolution produces the discriminator output.

\subsection{Optimization and bitrate sampling}

Separate AdamW optimizers~\cite{adamw} are used for the generator and
discriminator, both
with learning rate $3\times10^{-4}$, $\beta_1=0.8$, $\beta_2=0.99$,
$\epsilon=10^{-8}$, and weight decay 0.01. Biases, normalization parameters,
and the embedding parameters that store the RVQ codebooks are excluded from
weight decay. After a 25,000-update linear warmup, a single cosine-annealing
cycle following the SGDR form~\cite{sgdr} uses a maximum learning rate of
$3\times10^{-4}$, a minimum of $10^{-6}$, and a planned length of one million
updates. Training ends before any restart occurs.

Quantizer dropout~\cite{soundstream} varies the number of active RVQ layers
across training examples so that one nested quantizer learns multiple rates.
The released baselines set its probability to 0.5: half of the examples use
all 24 RVQ layers, while the other half uniformly selects one of the target
active-layer counts $\{1,6,12,24\}$. Thus, in expectation, the training
distribution is 12.5\%, 12.5\%, 12.5\%, and 62.5\% at 1, 6, 12, and 24~kbps.
Sampling is performed independently per example; inference always uses the
deterministic prefix requested for that frame.

\subsection{Training procedure, tuning, and checkpoint selection}

Training uses three-second (72,000-sample) chunks with 50\% shift. Both tracks use
eight GPUs and a global batch size of 192 (24 examples per GPU). Models are
trained for 1,700 epochs. An epoch is defined by source-utterance sampling,
not by one complete pass through the 651,907-utterance manifest: each of the
eight distributed workers selects 5,500 utterances from its corpus shard.
Each selected waveform is divided into three-second windows with 50\% shift,
and those windows are assembled into minibatches. The number of windows and
therefore optimizer updates depends on the durations of the utterances drawn
in that epoch and has a mean of 578 updates per epoch. Both Track~1 and Track~2 complete 983,325 updates in total. Both runs end at a learning rate of $1.25\times10^{-6}$, close to the end of the planned cosine cycle.

The three-second crop is a known training limitation. The encoder and decoder
each have a past field of view of 353 frames (3.53~s), or 7.06~s end to end,
excluding the additional STFT/ISTFT framing context. An isolated training crop
cannot populate the
farthest causal paths of either half, and is substantially shorter than the
complete end-to-end past field of view. Longer training segments
could therefore improve the learning of long-context behavior, but this was
not evaluated for the released baselines.

No pretrained model or external model weights are used, and there is no
fine-tuning stage: both released models are trained from random initialization
in a single end-to-end stage. We did not conduct a formal hyperparameter
sweep. The final model dimensions were chosen manually using the analytical
resource sheets so that Track~1 approached the compute budget and Track~2
remained below its parameter cap.

All epoch checkpoints were retained during training. The released checkpoint
is the final epoch-1700 checkpoint, not a checkpoint selected on the
reported test metrics. This choice matches the planned learning-rate schedule
and avoids selecting on the LRAC~1.0 evaluation sets. The public repository
contains both checkpoints, saved configurations, inference and scoring
recipes, and licenses~\cite{lrac2repo}. The checkpoint weights are released
under the Creative Commons Attribution-NonCommercial 4.0 International
(CC BY-NC 4.0) license; the recipe source code is Apache-2.0 licensed.

\section{Bitrates and Resource Accounting}
\label{sec:resources}

Both baselines operate at 1, 6, 12, and 24~kbps under the corresponding
challenge caps and reuse the 24-kbps output under the 32-kbps cap. The latter
is an upper bound, so this reuse is compliant. Both baselines use constant-size
RVQ indices and do not apply entropy-based rate optimization.

Table~\ref{tab:resources} gives the analytical maximum-rate resource totals.
Compute accounting counts each multiply--accumulate as two floating-point
operations and excludes FFT arithmetic, following the conventions used in the
published baseline-specific model-design sheets. Memory
bandwidth assumes two bytes per persistent value and includes parameter reads,
convolution state, STFT/ISTFT overlap state, and a fully populated attention
key/value cache; intermediate activations are excluded by the challenge
convention. The reported latency is algorithmic plus buffering latency, not
measured execution time.

\begin{table*}[t]
  \caption{Challenge limits and analytical resource use at the maximum native
  24-kbps operating point. Track~2's bandwidth penalty is calculated from its
  total memory bandwidth.}
  \label{tab:resources}
  \centering
  \footnotesize
  \begin{tabular}{lrrr}
    \toprule
    Quantity & Challenge limit & Track~1 & Track~2 \\
    \midrule
    Transmit compute (MFLOPS) & No separate cap & 384.286 & 190.748 \\
    Receive compute (MFLOPS) & $\leq 300$ & 294.276 & 132.073 \\
    Total compute (MFLOPS) & $\leq 700$ & 678.562 & 322.821 \\
    Buffering / algorithmic / total latency (ms)
      & total $\leq 30$ & 10 / 20 / 30 & 10 / 20 / 30 \\
    Trainable parameters & Track~2: $\leq 1.5$M
      & 3,179,362 & 1,478,626 \\
    Memory bandwidth (MB/s) & Track~2 penalty input
      & 694.883 & 333.536 \\
    Track~2 bandwidth penalty (points) & -- & N/A & 9.502 \\
    \bottomrule
  \end{tabular}
\end{table*}

Mixed-mode switching changes only the number of active layers in the shared,
nested RVQ. It does not instantiate another encoder or decoder, duplicate a
bitstream, reset streaming state, or activate a transition-only module. The
worst instantaneous resource case, including at a rate change, is therefore
the 24-layer mode already reported in Table~\ref{tab:resources}; switching
adds no separate peak in parameters, compute, latency, persistent state, or
Track~2 memory bandwidth.

The complete layer-by-layer calculations are published in separate Track~1
and Track~2 analytical model-design sheets~\cite{track1sheet,track2sheet}.
These VoCodec-specific worked-example spreadsheets include the architecture hyperparameters, per-block field of
view, parameter and persistent-value counts, transmit and receive compute,
latency, state traffic, and memory bandwidth. They are generated by a script
specific to this baseline implementation and are not general-purpose
calculators for other architectures.

\section{Evaluation and Results}
\label{sec:results}

We evaluate the final epoch-1700 checkpoints at 1, 6, 12, and 24~kbps. The
24-kbps output is also the baseline output for the 32-kbps cap. The LRAC~1.0
Open Test Set contains 600 clean, 200 noisy, and 200 reverberant utterances. The
now-public LRAC~1.0 Official Test Set---the blind set in the first challenge---
contains 90 clean, 90 real-world, and 20 simultaneous-talker utterances. Because
these baselines do not perform enhancement, the reference for an intrusive
metric is the exact codec input, whether clean, noisy, or reverberant.

Scoring is performed with VERSA version 1.1.0 (source commit
\texttt{2018867})~\cite{versa}. PESQ uses the \texttt{pesq} 0.0.4 package in
wideband mode after resampling both signals to 16~kHz~\cite{pesq}.
Reference-based SCOREQ (\SCOREQ) uses \texttt{scoreq-versa} 0.0.1, the
\emph{natural} data-domain model, and 16-kHz signals~\cite{scoreq}. UTMOS uses
the \texttt{utmos22\_strong} model from SpeechMOS at 16~kHz~\cite{utmos}, and
SHEET-SSQA uses the default model from
\texttt{unilight/sheet:v0.1.0}, also at 16~kHz~\cite{sheet}. Audiobox
Aesthetics 0.0.1 internally resamples to 16~kHz; we report its
content-enjoyment dimension (\ABox)~\cite{audiobox}. Thus, all five reported
objective metrics operate on 16-kHz signals and do not evaluate the 8--12-kHz
band directly; that upper band is covered only by the listening tests and the
spectral analysis in Section~\ref{sec:gain-analysis}. These metrics follow the
LRAC objective metric study~\cite{lracmetrics}. Higher is better for PESQ,
UTMOS, SHEET-SSQA, and \ABox; lower is better for \SCOREQ. Tables
\ref{tab:baseline-open} and \ref{tab:baseline-official} contain the mean
scores rounded to two decimals.

UTMOS, SHEET-SSQA, and \ABox\ are non-intrusive predictors: they score a
waveform without comparing it with the corresponding uncoded input. Their
absolute values therefore reflect both the input condition and any effect of
the codec, and should not be read directly as transparency scores.
Table~\ref{tab:uncoded-input} reports their mean scores on the uncoded inputs
using the same VERSA setup. The non-intrusive codec-output scores in
Tables~\ref{tab:baseline-open} and \ref{tab:baseline-official} should be
interpreted relative to the corresponding input row. For example, the Open
Test Set reverberant input has a UTMOS of 1.57 before coding; the Track~1 value of 1.56 at 24~kbps is therefore close to the input's own score. PESQ and \SCOREQ\ are omitted from
Table~\ref{tab:uncoded-input} because they are already reference-based.

We compare both LRAC 2.0 baselines with the LRAC 1.0 Track~1 baseline, since
all three target speech transparency. The LRAC 1.0 Track 2 baseline is excluded
because it was designed for speech enhancement. Based on the LRAC 1.0 scores
reported by the VoCodec authors~\cite{vocodec}, both new baselines obtain better
scores than the LRAC 1.0 transparency baseline on all five metrics at 1 and
6~kbps. The difference is particularly pronounced at 6~kbps: Track~1 increases
PESQ from 2.67 to 3.37 and Track~2 to 3.10; \SCOREQ\ decreases from 0.35 to
0.17 and 0.23, respectively; and UTMOS increases from 3.23 to 3.73 and 3.53,
respectively. The new Track~2 model achieves these improvements despite its
additional 1.5-million-parameter and memory-bandwidth constraints. The
LRAC~2.0 baselines also extend the supported operating range from 1 and 6~kbps
to 12 and 24~kbps. Taken together, the reported clean-condition objective
results indicate that LRAC~2.0 provides substantially stronger baseline
reference points than LRAC~1.0, particularly at 6~kbps, while extending
operation to higher bitrates and introducing a competitive memory-efficient
baseline under considerably stricter model-size constraints.

\begin{table}[t]
\centering
\caption{Mean non-intrusive scores of the uncoded evaluation inputs. These values
are shared by both tracks and all bitrate modes. Higher is better.}
\label{tab:uncoded-input}
\footnotesize
\setlength{\tabcolsep}{3.2pt}
\begin{tabular}{llccc}
\toprule
Set & Condition & UTMOS $\uparrow$ & SHEET $\uparrow$ & \ABox $\uparrow$ \\
\midrule
Open & Clean & 4.03 & 4.40 & 5.81 \\
Open & Noisy & 3.29 & 3.55 & 4.97 \\
Open & Reverberant & 1.57 & 3.18 & 4.45 \\
\midrule\midrule
Official & Clean & 4.05 & 4.54 & 5.86 \\
Official & Real-world & 2.80 & 3.72 & 4.85 \\
Official & Simultaneous & 1.33 & 2.63 & 4.38 \\
\bottomrule
\end{tabular}
\end{table}

\begin{table*}[t]
\centering
\caption{Published baseline results on the LRAC~1.0 Open Test Set. The
24-kbps output is also used under the 32-kbps cap. Higher is better except
\SCOREQ, for which lower is better.}
\label{tab:baseline-open}
\scriptsize
\setlength{\tabcolsep}{3.7pt}
\begin{tabular}{llrrrrrr}
\toprule
Condition & Track & Rate & PESQ $\uparrow$ & \SCOREQ $\downarrow$
  & UTMOS $\uparrow$ & SHEET $\uparrow$ & \ABox $\uparrow$ \\
\midrule
\multirow{8}{*}{Clean}
 & 1 & 1  & 1.29 & 0.83 & 1.88 & 2.50 & 4.40 \\
 & 1 & 6  & 3.37 & 0.17 & 3.73 & 4.22 & 5.62 \\
 & 1 & 12 & 3.83 & 0.11 & 3.85 & 4.31 & 5.71 \\
 & 1 & 24 & 3.94 & 0.10 & 3.89 & 4.33 & 5.74 \\
 & 2 & 1  & 1.19 & 1.04 & 1.56 & 2.16 & 4.00 \\
 & 2 & 6  & 3.10 & 0.23 & 3.53 & 4.07 & 5.52 \\
 & 2 & 12 & 3.47 & 0.16 & 3.71 & 4.23 & 5.65 \\
 & 2 & 24 & 3.57 & 0.14 & 3.76 & 4.26 & 5.68 \\
\midrule
\multirow{8}{*}{Noisy}
 & 1 & 1  & 1.26 & 0.72 & 1.64 & 2.27 & 3.75 \\
 & 1 & 6  & 3.03 & 0.19 & 3.09 & 3.42 & 4.72 \\
 & 1 & 12 & 3.59 & 0.15 & 3.19 & 3.51 & 4.84 \\
 & 1 & 24 & 3.73 & 0.14 & 3.21 & 3.52 & 4.88 \\
 & 2 & 1  & 1.17 & 0.86 & 1.44 & 2.06 & 3.46 \\
 & 2 & 6  & 2.77 & 0.24 & 2.94 & 3.30 & 4.64 \\
 & 2 & 12 & 3.17 & 0.19 & 3.08 & 3.42 & 4.78 \\
 & 2 & 24 & 3.25 & 0.18 & 3.11 & 3.44 & 4.81 \\
\midrule
\multirow{8}{*}{Reverberant}
 & 1 & 1  & 1.22 & 0.65 & 1.35 & 2.23 & 3.29 \\
 & 1 & 6  & 2.18 & 0.23 & 1.55 & 2.94 & 4.10 \\
 & 1 & 12 & 2.62 & 0.19 & 1.56 & 3.04 & 4.22 \\
 & 1 & 24 & 2.75 & 0.17 & 1.56 & 3.08 & 4.27 \\
 & 2 & 1  & 1.17 & 0.70 & 1.31 & 2.23 & 3.15 \\
 & 2 & 6  & 2.07 & 0.29 & 1.53 & 2.88 & 4.02 \\
 & 2 & 12 & 2.34 & 0.24 & 1.58 & 2.97 & 4.14 \\
 & 2 & 24 & 2.41 & 0.23 & 1.59 & 2.99 & 4.17 \\
\bottomrule
\end{tabular}
\end{table*}

\begin{table*}[t]
\centering
\caption{Published baseline results on the now-public LRAC~1.0 Official Test
Set. The 24-kbps output is also used under the 32-kbps cap. Higher is better
except \SCOREQ, for which lower is better.}
\label{tab:baseline-official}
\scriptsize
\setlength{\tabcolsep}{3.7pt}
\begin{tabular}{llrrrrrr}
\toprule
Condition & Track & Rate & PESQ $\uparrow$ & \SCOREQ $\downarrow$
  & UTMOS $\uparrow$ & SHEET $\uparrow$ & \ABox $\uparrow$ \\
\midrule
\multirow{8}{*}{Clean}
 & 1 & 1  & 1.29 & 0.75 & 2.03 & 2.90 & 4.28 \\
 & 1 & 6  & 3.20 & 0.16 & 3.66 & 4.46 & 5.64 \\
 & 1 & 12 & 3.66 & 0.11 & 3.77 & 4.51 & 5.75 \\
 & 1 & 24 & 3.81 & 0.10 & 3.81 & 4.52 & 5.78 \\
 & 2 & 1  & 1.19 & 1.00 & 1.66 & 2.39 & 3.85 \\
 & 2 & 6  & 2.82 & 0.24 & 3.29 & 4.33 & 5.51 \\
 & 2 & 12 & 3.25 & 0.16 & 3.53 & 4.43 & 5.65 \\
 & 2 & 24 & 3.35 & 0.15 & 3.57 & 4.45 & 5.69 \\
\midrule
\multirow{8}{*}{Real-world}
 & 1 & 1  & 1.28 & 0.66 & 1.58 & 2.58 & 3.59 \\
 & 1 & 6  & 2.87 & 0.18 & 2.73 & 3.56 & 4.61 \\
 & 1 & 12 & 3.40 & 0.14 & 2.82 & 3.66 & 4.73 \\
 & 1 & 24 & 3.54 & 0.13 & 2.85 & 3.70 & 4.78 \\
 & 2 & 1  & 1.22 & 0.81 & 1.42 & 2.33 & 3.26 \\
 & 2 & 6  & 2.61 & 0.23 & 2.59 & 3.43 & 4.51 \\
 & 2 & 12 & 3.02 & 0.17 & 2.75 & 3.58 & 4.65 \\
 & 2 & 24 & 3.12 & 0.16 & 2.78 & 3.61 & 4.67 \\
\midrule
\multirow{8}{*}{Simultaneous}
 & 1 & 1  & 1.15 & 0.55 & 1.27 & 2.10 & 3.13 \\
 & 1 & 6  & 2.03 & 0.28 & 1.34 & 2.42 & 4.02 \\
 & 1 & 12 & 2.54 & 0.23 & 1.34 & 2.52 & 4.14 \\
 & 1 & 24 & 2.72 & 0.22 & 1.34 & 2.51 & 4.17 \\
 & 2 & 1  & 1.11 & 0.63 & 1.26 & 2.24 & 3.03 \\
 & 2 & 6  & 1.90 & 0.33 & 1.32 & 2.44 & 3.99 \\
 & 2 & 12 & 2.23 & 0.28 & 1.33 & 2.45 & 4.06 \\
 & 2 & 24 & 2.30 & 0.26 & 1.32 & 2.47 & 4.09 \\
\bottomrule
\end{tabular}
\end{table*}

\subsection{Spanish and Mandarin validation diagnostics}
\label{sec:language-validation-results}

The LRAC~1.0 evaluation sets do not provide targeted Spanish and Mandarin
coverage. We therefore construct deterministic, speaker-balanced diagnostic
subsets from the LRAC~2.0 validation split
of Common Voice v26~\cite{commonvoice}. Each subset contains 100 unmodified
24-kHz utterances.
The Spanish subset covers all 46 available speakers and 9.51 minutes of audio;
the Mainland Mandarin (\texttt{zh-CN}) subset covers all 41 available speakers
and 9.47 minutes. Using one source corpus for both languages limits, but does
not eliminate, recording-condition differences. Because these utterances come
from the model-development validation split, the results are diagnostic and
are not a substitute for held-out multilingual evaluation.

Table~\ref{tab:language-validation} reports both published models at 12 and
24~kbps using the same VERSA configuration as the main results. The 24-kbps
output is also the output submitted under the 32-kbps cap. The uncoded rows
provide the corresponding baselines for the three non-intrusive metrics; PESQ
and \SCOREQ\ are omitted from those rows because an identity comparison is not
informative.

\begin{table*}[t]
\centering
\caption{Published baseline results on speaker-balanced Spanish and Mainland
Mandarin subsets of the LRAC~2.0 validation split. The 24-kbps output
is also used under the 32-kbps cap. Higher is better except \SCOREQ, for which
lower is better.}
\label{tab:language-validation}
\footnotesize
\begin{tabular}{lllccccc}
\toprule
Language & Model & Signal or rate & PESQ $\uparrow$ & \SCOREQ $\downarrow$
  & UTMOS $\uparrow$ & SHEET $\uparrow$ & \ABox $\uparrow$ \\
\midrule
Spanish & -- & Uncoded input & -- & -- & 3.03 & 4.23 & 4.71 \\
        & Track~1 & 12~kbps & 3.66 & 0.17 & 2.86 & 4.11 & 4.59 \\
        & Track~1 & 24~kbps & 3.80 & 0.15 & 2.91 & 4.16 & 4.63 \\
        & Track~2 & 12~kbps & 3.30 & 0.24 & 2.72 & 3.97 & 4.49 \\
        & Track~2 & 24~kbps & 3.40 & 0.22 & 2.77 & 4.01 & 4.53 \\
\midrule\midrule
Mandarin & -- & Uncoded input & -- & -- & 2.66 & 4.19 & 4.26 \\
         & Track~1 & 12~kbps & 3.53 & 0.18 & 2.57 & 4.11 & 4.13 \\
         & Track~1 & 24~kbps & 3.69 & 0.16 & 2.61 & 4.14 & 4.16 \\
         & Track~2 & 12~kbps & 3.13 & 0.25 & 2.43 & 3.97 & 4.02 \\
         & Track~2 & 24~kbps & 3.25 & 0.23 & 2.49 & 4.01 & 4.05 \\
\bottomrule
\end{tabular}
\end{table*}

For both languages and both tracks, moving from 12 to 24~kbps improves PESQ
and all three non-intrusive scores while reducing \SCOREQ. At 24~kbps, the
Track~1 non-intrusive scores are within 0.05--0.12 points of the corresponding
uncoded-input scores. This diagnostic shows no obvious failure on either
language in the sampled validation data, but the non-held-out setting prevents
a stronger multilingual-generalization claim.

\section{Analysis}
\label{sec:analysis}

\subsection{Effect of training-bitrate distribution}
\label{sec:bitrate-distribution}

On the clean condition of the LRAC~1.0 Open Test Set, the released Track~1
model is substantially weaker at 1~kbps than the original VoCodec result
reported on the same material~\cite{vocodec}. Its PESQ, \SCOREQ, UTMOS, SHEET,
and \ABox\ scores are respectively 1.29, 0.83, 1.88, 2.50, and 4.40, compared
with VoCodec's 1.95, 0.40, 3.24, 3.55, and 5.31. At 6~kbps, however, the two
systems are broadly comparable: the corresponding results are 3.37, 0.17,
3.73, 4.22, and 5.62 for the released baseline and 3.20, 0.17, 3.73, 4.22,
and 5.66 for VoCodec. Lower \SCOREQ\ is better; higher is better for the other
metrics.

This is a diagnostic comparison, not a controlled reproduction. The systems
differ in training-data composition (less than 25\% non-English speech in the
LRAC~1.0 release versus about 62\% in the present training manifest), checkpoint selection (VoCodec selected
its best validation checkpoint, whereas we report the final epoch), training
length (approximately 500,000 versus 983,325 updates), model dimension and RVQ
depth (192 dimensions and six layers versus 176 dimensions and 24 layers),
and independent execution of the scoring. VoCodec does not report its
quantizer-dropout schedule.

This low-rate deficit motivates studying whether increasing the frequency of
1-kbps-only training examples improves that operating point, and how the
nested RVQ couples optimization across rates. We compare three bitrate-sampling
distributions over 1, 6, 12, and 24~kbps. The \emph{Published} model assigns
probabilities of 12.5\%, 12.5\%, 12.5\%, and 62.5\%, respectively. The
\emph{Uniform} model assigns 25\% to every rate, whereas the
\emph{Endpoint-weighted} model assigns 40\%, 10\%, 10\%, and 40\%, emphasizing
the 1- and 24-kbps endpoints. The two alternative models are otherwise
architecturally identical to the published Track~1 model.

Table~\ref{tab:bitrate-ablation-clean} compares the three training
distributions on the clean condition of the LRAC~1.0 Open Test Set. The
uniform distribution improves every reported 1-kbps metric relative to the
published model, but the improvement is moderate compared with the
endpoint-weighted model. At 1~kbps, moving from the published to
endpoint-weighted model changes PESQ from 1.29 to 1.78, \SCOREQ\ from 0.83 to
0.50, UTMOS from 1.88 to 2.91, SHEET from 2.50 to 3.28, and \ABox\ from 4.40
to 5.10.

\begin{table*}[t]
\centering
\caption{Track~1 bitrate-distribution analysis on the clean condition of the
LRAC~1.0 Open Test Set. Higher is better except \SCOREQ, for which lower is
better.}
\label{tab:bitrate-ablation-clean}
\footnotesize
\begin{tabular}{lrrrrrr}
\toprule
Training distribution & Rate & PESQ $\uparrow$ & \SCOREQ $\downarrow$
 & UTMOS $\uparrow$ & SHEET $\uparrow$ & \ABox $\uparrow$ \\
\midrule
Published & 1  & 1.29 & 0.83 & 1.88 & 2.50 & 4.40 \\
          & 6  & 3.37 & 0.17 & 3.73 & 4.22 & 5.62 \\
          & 12 & 3.83 & 0.11 & 3.85 & 4.31 & 5.71 \\
          & 24 & 3.94 & 0.10 & 3.89 & 4.33 & 5.74 \\
\midrule
Uniform   & 1  & 1.55 & 0.65 & 2.39 & 2.88 & 4.82 \\
          & 6  & 3.18 & 0.18 & 3.63 & 4.18 & 5.61 \\
          & 12 & 3.44 & 0.14 & 3.73 & 4.26 & 5.68 \\
          & 24 & 3.50 & 0.13 & 3.75 & 4.27 & 5.70 \\
\midrule
Endpoint-weighted & 1  & 1.78 & 0.50 & 2.91 & 3.28 & 5.10 \\
                  & 6  & 3.14 & 0.18 & 3.63 & 4.19 & 5.62 \\
                  & 12 & 3.47 & 0.14 & 3.73 & 4.27 & 5.68 \\
                  & 24 & 3.55 & 0.13 & 3.76 & 4.29 & 5.70 \\
\bottomrule
\end{tabular}
\end{table*}

The additional 1-kbps-only training examples are accompanied by a higher-rate
trade-off.
For the Open Test Set clean condition, the endpoint-weighted run is worse than
or equal to the published model on every listed higher-rate metric. The
reference-based PESQ and \SCOREQ\ both worsen at 12 and 24~kbps, while UTMOS,
SHEET, and \ABox\ change more modestly within their respective scales. The
uniform model shows the same general pattern: a partial recovery at 1~kbps and
lower quality at the higher operating points.

These results do not support a simple explanation based on the number of
examples drawn at each exact rate. Because RVQ prefixes are nested, a layer is
active whenever the sampled rate includes it. The cumulative activation
probability of a layer group can therefore differ substantially from the
probability of drawing its corresponding exact rate. Layer~1 is active for
every example, although increasing the number of 1-kbps-only examples more
strongly optimizes reconstruction using that layer alone. Across the three
single runs, higher-rate PESQ broadly follows how
often the layers newly required at that rate are active. At 6~kbps, cumulative
activation of layers 2--6 is 87.5\%, 75\%, and 60\% for the Published,
Uniform, and Endpoint-weighted models, and PESQ follows the same order at
3.37, 3.18, and 3.14. At 12~kbps, the Published model activates layers 7--12
on 75\% of examples and obtains 3.83 PESQ, while both alternatives activate
them on 50\% and obtain similar PESQ values of 3.44 and 3.47. At 24~kbps,
activation of layers 13--24 is 62.5\%, 25\%, and 40\%, and PESQ is 3.94, 3.50,
and 3.55. Conversely, 1-kbps PESQ follows the probability of drawing the
one-layer mode itself: probabilities of 12.5\%, 25\%, and 40\% correspond to
PESQ values of 1.29, 1.55, and 1.78. This descriptive pattern is consistent
with the training frequency of each nested layer group affecting its operating
point, but the single-run comparison does not isolate a causal effect.

The decision to retain the Published distribution is informed by the
LRAC~2.0 evaluation weighting. The challenge weights do not prescribe optimal
training probabilities, and the Published probabilities are not proportional
to the score shares. The weights do, however, make losses at the higher-rate
quality operating points consequential. The rules divide each assessment
weight equally among the caps at which it is evaluated~\cite{lrac2026rules},
giving
Table~\ref{tab:capweights}.

\begin{table}[t]
\caption{Share of the LRAC~2.0 aggregate score (\%) assigned at each bitrate
cap, following the division specified by the challenge rules.}
\label{tab:capweights}
\centering
\scriptsize
\setlength{\tabcolsep}{2.7pt}
\begin{tabular}{lccccc}
\toprule
Cap (kbps) & 1 & 6 & 12 & 24 & 32 \\
\midrule
Quality (MUSHRA-1S~\cite{mushra1s}, DCR~\cite{p800})
  & 11 & 11 & 26 & 11 & 26 \\
Intelligibility (DRT~\cite{drt}) & 15 & -- & -- & -- & -- \\
\midrule
Total & 26 & 11 & 26 & 11 & 26 \\
\bottomrule
\end{tabular}
\end{table}

The 1-kbps cap carries 26\% of the aggregate score, but 15 percentage points
come from DRT intelligibility. Among the six non-baseline Track~1 participant
systems in LRAC~1.0, 1-kbps DRT results span 5.12 points after normalization,
whereas 1-kbps clean-speech MUSHRA results span 29.98
points~\cite{lrac2025results}. In
LRAC~2.0, the 12-, 24-, and 32-kbps caps together carry 63 of the 85 quality
percentage points, or 74\% of the quality weight. The 24-layer operating point,
which also serves the 32-kbps cap, carries 37\% of the complete aggregate
score. At 12 and 24~kbps, the Endpoint-weighted model loses 0.36--0.39 PESQ
and worsens \SCOREQ\ by 0.03 relative to the Published model, while UTMOS,
SHEET, and \ABox\ change by at most 0.13. The baseline therefore retains the
Published distribution and accepts weaker 1-kbps quality in exchange for
better higher-rate fidelity.

\subsection{Codec gain and input-level sensitivity}
\label{sec:gain-analysis}

A transparent codec should ideally preserve the input level and spectral
balance. We test whether the published Track~1 model does so consistently as
input level changes. We partition the validation manifest into 22 source--locale
groups: 13 Common Voice locales, three MLS languages, and one group for each of 
LibriVox/DNS5, EARS, GLOBE, LibriTTS, AISHELL-3, and VCTK. We draw eight validation utterances 
from each of 22 source--locale groups, for 176 utterances in total. For an utterance longer
than six seconds, we select its highest-energy hop-aligned six-second interval;
shorter utterances are retained in full. Speech activity is estimated from
25-ms energy frames at a 10-ms hop. A frame is active when its level exceeds
the larger of $-70$~dBFS and 35~dB below the utterance's 90th-percentile frame
level, and 20~ms of context is added on either side. The complete waveform is
then scaled to a dBFS active-speech level of $-40$, $-35$, $-30$, $-25$, or
$-20$~dBFS, without clipping. Here, ``dBFS active-speech level'' denotes RMS
over samples selected by our energy-based activity mask, relative to digital
full scale. It is not the standardized ITU-T P.56 active speech level
measurement~\cite{p56}.

For input $x$, decoded output $y$, and the input-derived active-sample set
$\mathcal{A}$, the broadband gain is
\begin{equation}
  G_{\mathrm{RMS}} = 20\log_{10}
  \frac{\operatorname{RMS}(y_{\mathcal{A}})}
       {\operatorname{RMS}(x_{\mathcal{A}})}.
  \label{eq:rms-gain}
\end{equation}
The same mask is used for input and output. Table~\ref{tab:gain-level} reports
the mean over utterances. At 12 and 24~kbps, the broadband gain remains within
0.06~dB of unity gain (0~dB) at every tested level. At 6~kbps, attenuation reaches
0.21~dB at the loudest level. The 1-kbps mode is more level dependent: its
mean gain is near $-0.4$~dB from $-40$ to $-30$~dBFS active-speech level, then
falls to $-0.71$ and $-1.49$~dB at $-25$ and $-20$~dBFS active-speech level,
respectively.

\begin{table}[t]
  \caption{Mean active-speech output/input RMS gain in dB. Input levels are
  dBFS active-speech levels.}
  \label{tab:gain-level}
  \centering
  \footnotesize
  \begin{tabular}{rrrrr}
    \toprule
    Target level & 1 kbps & 6 kbps & 12 kbps & 24 kbps \\
    \midrule
    $-40$ dBFS & $-0.43$ & $-0.04$ & $+0.01$ & $+0.02$ \\
    $-35$ dBFS & $-0.41$ & $-0.05$ & $+0.00$ & $+0.01$ \\
    $-30$ dBFS & $-0.40$ & $-0.06$ & $+0.01$ & $+0.02$ \\
    $-25$ dBFS & $-0.71$ & $-0.10$ & $+0.00$ & $+0.02$ \\
    $-20$ dBFS & $-1.49$ & $-0.21$ & $-0.06$ & $-0.02$ \\
    \bottomrule
  \end{tabular}
\end{table}

\begin{figure*}[t]
  \centering
  \includegraphics[width=0.92\textwidth]{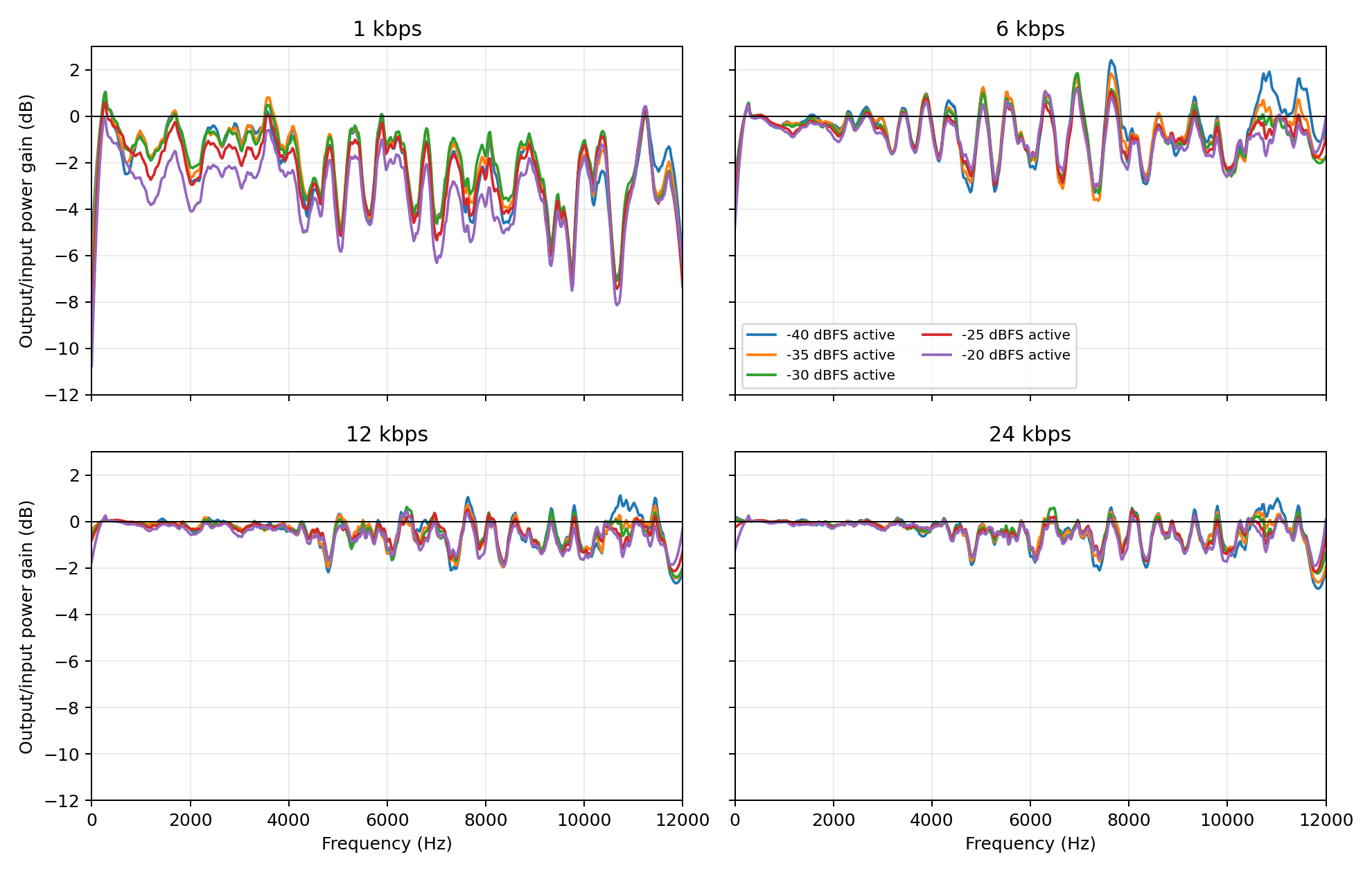}
  \caption{Aggregate output/input power-spectral gain for the published
  Track~1 model. Each curve uses the same 176 utterances normalized to the
  indicated dBFS active-speech level. A value of 0~dB denotes perfect power
  preservation at that frequency. Curves are smoothed across frequency for
  visualization; band totals and broadband gains are computed from unsmoothed
  powers. The common vertical scale extends to $-12$~dB so that the 1-kbps
  curves are not clipped.}
  \label{fig:spectral-transfer}
\end{figure*}

We also compare aggregate input and output power spectra. A 1,024-point Hann
STFT with a 240-sample hop is applied without centering. For each frequency
bin, powers are summed over speech-active frames and utterances. If
$X_u(t,f)$ and $Y_u(t,f)$ are the input and output STFT coefficients for
utterance $u$, the spectral gain is
\begin{equation}
  G(f)=10\log_{10}
  \frac{\sum_{u,t\in\mathcal{A}_u}|Y_u(t,f)|^2}
       {\sum_{u,t\in\mathcal{A}_u}|X_u(t,f)|^2}.
  \label{eq:spectral-gain}
\end{equation}
Figure \ref{fig:spectral-transfer} shows the resulting curves after 21-bin,
second-order Savitzky--Golay smoothing for readability. The 1-kbps mode
attenuates much of the spectrum, particularly at louder input levels and high
frequencies. At $-30$~dBFS active-speech level, the aggregate 8--12-kHz gains
are $-2.17$, $-1.00$, $-0.46$, and $-0.36$~dB at 1, 6, 12, and 24~kbps, respectively.
The higher-rate modes preserve low-frequency power closely. All modes also
show repeatable peak--trough structure above approximately 4~kHz. Because the same 
utterances are used at all five levels, we check that this structure is not specific 
to either their levels or their content. After separating the slowly varying spectral 
response from the finer ripple, we compare the five level-specific curves and repeat 
the analysis on 1,000 independent Open Test Set utterances spanning clean, noisy, 
and reverberant conditions. The main peaks and troughs generally recur at similar 
frequencies, most clearly at 1 and 6~kbps. Agreement is weaker at 12 and 24~kbps, 
where the ripple itself is smaller and more dependent on the evaluated material. 
The controlled validation curves also show approximately 2--3~dB of roll-off 
immediately below 12~kHz at every rate. This analysis does not isolate whether 
these effects originate in the learned time--frequency projections, magnitude/phase 
reconstruction, or the decoder, and their audibility requires subjective evaluation.

\subsection{Input-gain sensitivity of embeddings and codewords}
\label{sec:embedding-gain}

We next examine whether the encoder and first RVQ layer respond to input gain
differently in quiet and loud speech regions. Gain is already explicit at the
encoder input: multiplying a waveform by $g$ adds $\log g$ to every
log-magnitude STFT bin above the input floor while leaving wrapped phase
unchanged. The first pointwise projection therefore maps an ideal gain change
to a fixed latent direction, but the nonlinear encoder and quantizer need not
preserve this simple relationship.

\begin{figure*}[t]
  \centering
  \includegraphics[width=0.98\textwidth]{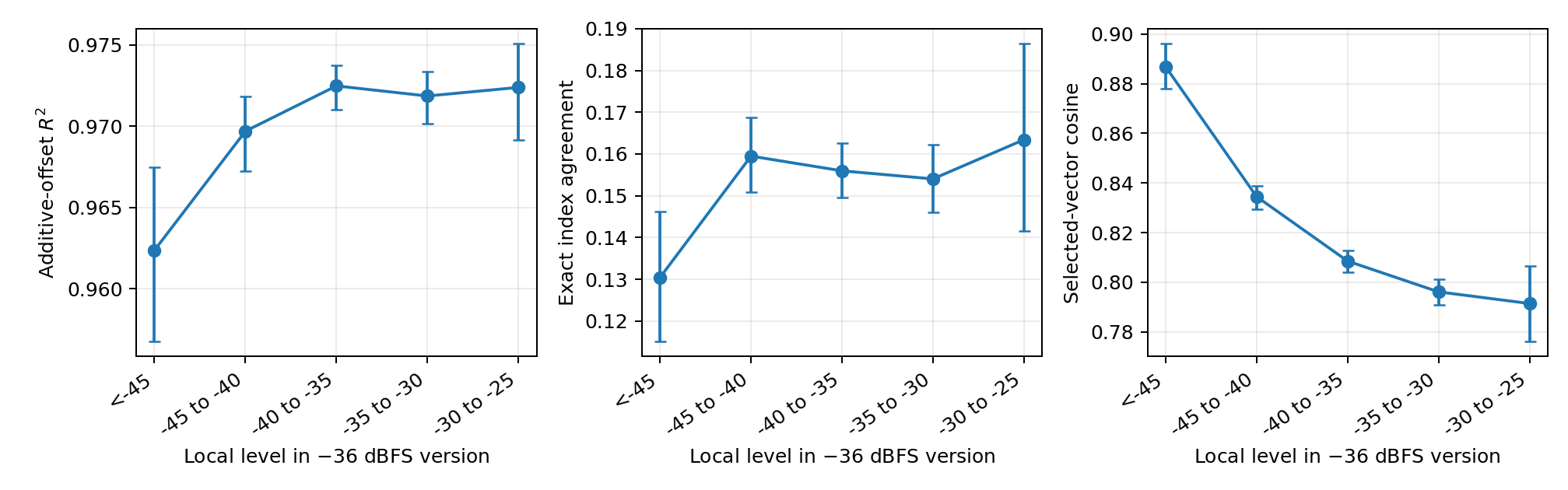}
  \caption{Sensitivity of encoder embeddings and first-layer RVQ selections
  to a 10-dB input-gain change, stratified by causal 200-ms active-speech level
  in the $-36$-dBFS version. All three panels compare the same speech frames
  in the $-36$- and $-26$-dBFS versions; the horizontal-axis bucket is always
  assigned from the former. Error bars are 95\% utterance-cluster bootstrap
  intervals.}
  \label{fig:local-level-sensitivity}
\end{figure*}

We normalize the same 176 utterances to $-36$ and $-26$~dBFS active-speech
level and reuse one speech-activity mask for both versions. For each active
encoder frame, a causal 200-ms window determines its local level. Frames are
then grouped by the local level in the $-36$~dBFS version, while every paired
frame retains identical speech content and a 10-dB gain difference. This gives
70,879 paired frames. Within each level bucket, we first calculate the mean
embedding difference $\bar{\delta}$ between the $-26$- and $-36$-dBFS
versions. We then add this same fixed vector to every lower-gain embedding and
compare the result with its actual higher-gain counterpart:
$\hat{z}^{(-26)}_i=z^{(-36)}_i+\bar{\delta}$. The resulting $R^2$ is one minus
the approximation-error energy divided by the centered energy of the actual
higher-gain embeddings. This is a descriptive additive approximation, not a
trained regression model. Figure~\ref{fig:local-level-sensitivity} reports
this $R^2$, exact agreement of the selected first-layer index, and cosine
similarity between the two selected codebook vectors.

The additive approximation remains accurate throughout the observed level
range: $R^2$ is 0.962 in the quietest bucket and approximately 0.97 elsewhere.
The gain change therefore remains largely a shared latent displacement, with
some additional content-dependent variation in very quiet regions. In
contrast, the middle panel shows that only 13--16\% of the same frames select
the same first-layer index in their $-36$- and $-26$-dBFS versions. The
quantizer therefore usually changes its decision at every local level. The
geometry of those changes does depend on level. Mean cosine similarity between
selected codebook vectors decreases from 0.887 in the quietest bucket to
approximately 0.79 in the loudest populated buckets. Thus, gain changes in
quiet regions tend to select nearby codewords, whereas the corresponding
selections are farther apart in louder regions.

This behavior does not arise from two disjoint level-specific codebooks. Over
the complete experiment, both gain conditions use all 1,024 entries. In the
three well-populated central level buckets, the lower-gain condition uses at
least 963 entries, and all but at most two of them also occur in the paired
higher-gain condition. The gain change therefore alters framewise selections
and their probabilities within a substantially shared codebook.

\subsection{Codebook utilization across RVQ layers}
\label{sec:codebook-utilization}

We test all 24 Track~1 codebooks on the complete validation manifest: 5,500
utterances spanning 22 source--locale groups and 2,382,316 speech-active
codec frames. We retain at most six seconds per utterance and preserve natural
levels, whose dBFS active-speech levels range from $-54.5$ to $-13.4$~dBFS
($-34.0$ to $-17.0$~dBFS between the 5th and 95th percentiles). Every
codebook has 100\% observed occupancy. Index entropy is 9.912 bits in layer~1
and 9.966--9.999 bits thereafter, close to the 10-bit maximum; the most
frequent entry accounts for 0.247\% of layer-1 selections and 0.111--0.155\%
in later layers. Thus, no codebook exhibits observed index collapse. However,
high occupancy and entropy demonstrate only diverse index selection; they
cannot show that a layer makes a material, decoder-useful correction.

Supplementary Appendix~\ref{app:rvq-geometry} examines the learned projection
spans and residual geometry. It finds shrinking
projection novelty and weakening residual--correction alignment in later
layers, while emphasizing that 176-dimensional residual norm is not a training
objective and cannot rank decoded utility. We therefore use the direct
decoder-aware tests below for the main conclusion.

\subsection{Decoder-aware RVQ contribution}
\label{sec:decoded-rvq-contribution}

We decode every RVQ prefix for 440 validation utterances, sampling 20 utterances
from each of the 22 source--locale groups defined in
Section~\ref{sec:gain-analysis},
and retain up to six seconds per utterance at its natural input level.
Only the 1-, 6-, 12-, and 24-layer configurations were
used as training operating points. All intermediate configurations are
diagnostic truncations and are not treated as supported bitrate modes. For
each configuration we calculate the unweighted multi-scale mel loss used
during training and PESQ against the exact codec input.

\begin{figure*}[t]
  \centering
  \includegraphics[width=0.94\textwidth]{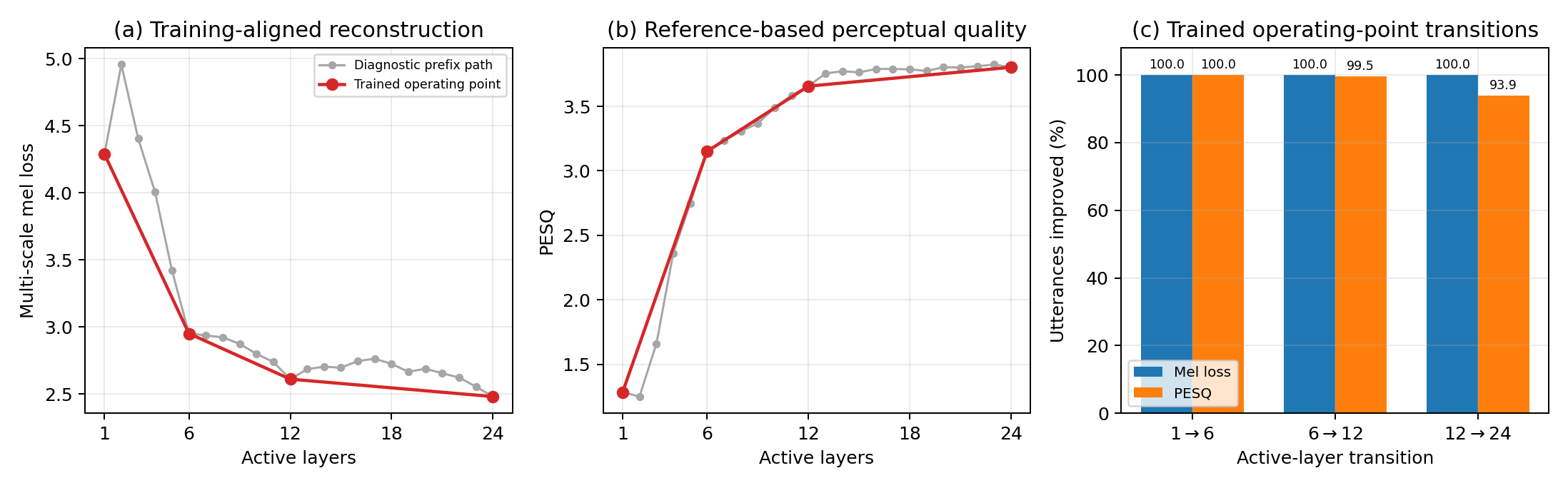}
  \caption{Decoder-aware RVQ analysis for the published Track~1 model. In
  (a) and (b), the gray path contains all sequential prefixes and the red path
  connects only the four trained operating points; intermediate active-layer
  configurations are diagnostic only. Panel (c) gives the percentage of
  utterances improved by each transition between consecutive trained
  operating points.}
  \label{fig:decoded-rvq-analysis}
\end{figure*}

Figure~\ref{fig:decoded-rvq-analysis}(a)--(b) distinguishes the four trained
operating points from the diagnostic prefix path. At the trained points, mel
loss decreases from 4.29 to 2.95, 2.61, and 2.48, while PESQ increases from
1.29 to 3.15, 3.66, and 3.80. For a transition between trained operating
points $a$ and $b$, define the decoded change as
$\Delta y_{a\rightarrow b}=y_b-y_a$, where $y_N$ is the waveform decoded from
the first $N$ RVQ layers. The 1$\rightarrow$6, 6$\rightarrow$12, and
12$\rightarrow$24 transitions reduce mean mel loss by 1.34, 0.34, and 0.13
and increase mean PESQ by 1.87, 0.51, and 0.15, respectively. Mel loss improves
for every utterance at all three transitions; PESQ improves for 100.0\%,
99.5\%, and 93.9\% of utterances, as shown in panel (c).

These results have three direct implications. First, the nonlinear decoder
uses the additional information supplied at each successively trained
operating point; even the aggregate addition of layers 13--24 improves both
metrics for most utterances. Second, the gains diminish as bitrate increases:
the 12$\rightarrow$24 transition adds the largest group of layers but produces
the smallest improvement. Third, nested RVQ structure alone does not make
every prefix a valid operating mode. Both metrics are non-monotonic along the
diagnostic prefix path at several intermediate truncations, so a prefix
intended for deployment should be exposed explicitly during training. The 
analysis supports the collective utility of the trained layer groups, but the prefix comparison alone does not identify the contribution of an individual layer such as layer~23 or 24.

Each trained operating point also permits an intervention on its terminal RVQ
layer: layers 1, 6, 12, and 24 for 1, 6, 12, and 24~kbps, respectively. No
later code selection at that operating point depends on the terminal
correction. We preserve all preceding layers and compare the normal terminal
sequence with two perturbations. The first randomly permutes its indices over
time within each utterance, preserving the exact utterance-level histogram.
The second replaces its code-dependent correction at every frame by the
population mean estimated from the complete validation-set histogram while
retaining its output-projection bias. Both perturbations are outside the
training distribution, but applying the same test at all four rates provides
a direct comparison of the information carried by each terminal sequence.

\begin{table*}[t]
  \caption{Terminal-layer intervention on 440 validation utterances. Mel-loss
  and PESQ changes are relative to the normal output at the same trained
  operating point. ``Mean'' replaces the terminal
  code-dependent correction by its validation-population mean while retaining
  the output-projection bias.}
  \label{tab:terminal-layer-intervention}
  \centering
  \footnotesize
  \begin{tabular}{rrrrrrr}
    \toprule
    Rate & Normal & \multicolumn{2}{c}{Mel-loss change (\%)} & Normal &
    \multicolumn{2}{c}{PESQ change (\%)} \\
    \cmidrule(lr){3-4}\cmidrule(lr){6-7}
    (kbps) & mel & Shuffled & Mean & PESQ & Shuffled & Mean \\
    \midrule
    1  & 4.29 & $+208.40$ & $+247.69$ & 1.29 & $-15.67$ & $-14.18$ \\
    6  & 2.95 & $+13.50$  & $+11.29$  & 3.15 & $-19.38$ & $-13.78$ \\
    12 & 2.61 & $+4.02$   & $+2.48$   & 3.66 & $-3.41$  & $-2.17$ \\
    24 & 2.48 & $+0.45$   & $+0.23$   & 3.80 & $-0.23$  & $-0.09$ \\
    \bottomrule
  \end{tabular}
\end{table*}

Table~\ref{tab:terminal-layer-intervention} shows that the frame-aligned
terminal sequence is critical at the lower rates. At 1~kbps the terminal layer
is the complete RVQ representation, so the large degradation under either
perturbation is expected. At 6~kbps, shuffling layer~6
increases mel loss by 13.50\% and reduces PESQ by 19.38\%; replacing it by its
population mean increases mel loss by 11.29\% and reduces PESQ by 13.78\%. Both
perturbations worsen PESQ for 99.8\% of utterances. This complements the
diagnostic 5$\rightarrow$6-layer transition, for which normal decoding
improves mel loss from 3.42 to 2.95 and PESQ from 2.75 to 3.15: the
frame-varying sixth-layer correction carries much of that improvement rather
than acting only as an average offset. Layer~12 remains useful but has a
smaller effect; its two perturbations reduce PESQ by 3.41\% and 2.17\% and
worsen it for 94.1\% and 90.5\% of utterances.

Layer~24 behaves differently. Shuffling and mean replacement increase mel loss
consistently but by only 0.45\% and 0.23\%, and reduce mean PESQ by less than
0.01 (0.23\% and 0.09\%). PESQ worsens for only 59.5\% and 58.4\% of
utterances, and the
mean PESQ change under population-mean replacement has a 95\% bootstrap
interval that includes zero.
The weak layer-24 result is therefore not a generic consequence of perturbing
the terminal layer: the same tests cause much larger, directionally consistent
degradation at 1, 6, and 12~kbps. Its frame-varying indices are detectable by
the training-aligned mel objective, but their perceptual utility is not
established by PESQ.

Supplementary Appendix~\ref{app:implicit-bitrate} shows that 86.6\% of
layer~24's correction energy lies in its pooled mean. This pooled mean combines
the mean codeword-dependent correction and output-projection bias; it is not
the bias alone. Its dominance is consistent with mean replacement preserving
nearly all measured performance, but does not establish that the complete
layer is removable: the replacement retains the mean correction, no 23-layer
operating point was trained, and subjective perception may reveal effects not
captured by the two metrics.

Supplementary Appendix~\ref{app:implicit-bitrate} examines whether the shared
decoder input implicitly identifies the number of active RVQ layers even though explicit bitrate conditioning information is not provided.

\section{Conclusion}
\label{sec:conclusion}

We presented reproducible Track~1 and Track~2 baseline systems for LRAC~2.0.
The baselines adapt VoCodec to four native constant-rate operating points,
bounded streaming attention, a common 30-ms latency limit, and the Track~2
parameter and memory-bandwidth constraints. The report documents the data,
architecture, losses, optimization, actual rates, analytical resources,
evaluation process, and checkpoint-selection procedure expected in a
participant entry paper. In these single-run objective evaluations, increasing
the probability of 1-kbps training examples improved the lowest-rate scores
while reducing several higher-rate scores. The published model preserves
broadband gain closely at its higher rates, while
the 1-kbps mode shows greater level and high-frequency dependence. A 10-dB
input-level change mainly produces an additive displacement in the encoder
space, yet changes most first-layer code indices. Across the complete
validation set, all 24 codebooks have complete observed occupancy and
near-maximal entropy, but occupancy alone does not measure decoded utility.
Decoder-aware comparisons show diminishing but consistent gains between the
four trained operating points, including from 12 to 24 active layers. The
terminal-layer interventions show that frame-varying indices are critical at
1 and 6~kbps, remain useful at 12~kbps, and have only a small measured effect
at layer~24. For layer~24, the mel-loss effect is consistent but its PESQ
effect is small and directionally weak; this does not establish that the
complete layer is removable. Finally, both metrics are non-monotonic along the diagnostic prefix path, showing that nested RVQ structure alone does not make every possible prefix a supported
operating mode. Supplementary analyses provide the deeper projection, residual, and implicit-bitrate
diagnostics.

\section{Acknowledgments}

We thank the Data Team at Cisco Collaboration AI for their support in curating and augmenting the training datasets used in the baseline development. In particular, we acknowledge the contributions of Ayoub Zaidour, and Alexandra Meier. The authors acknowledge the use of the GPT-5.6 Sol and Claude Opus 5.5 AI agents as assistive tools for coding, debugging, analysis of the baseline systems, and drafting and
editing this report. All AI-assisted outputs were reviewed, verified, and revised by the authors as appropriate. The authors retain full responsibility for the methodology, results, interpretations, and final content of this
report.

\clearpage
\appendix

\section{Supplementary RVQ Projection and Residual Analysis}
\label{app:rvq-geometry}

\begin{figure*}[!t]
  \centering
  \includegraphics[width=0.94\textwidth]{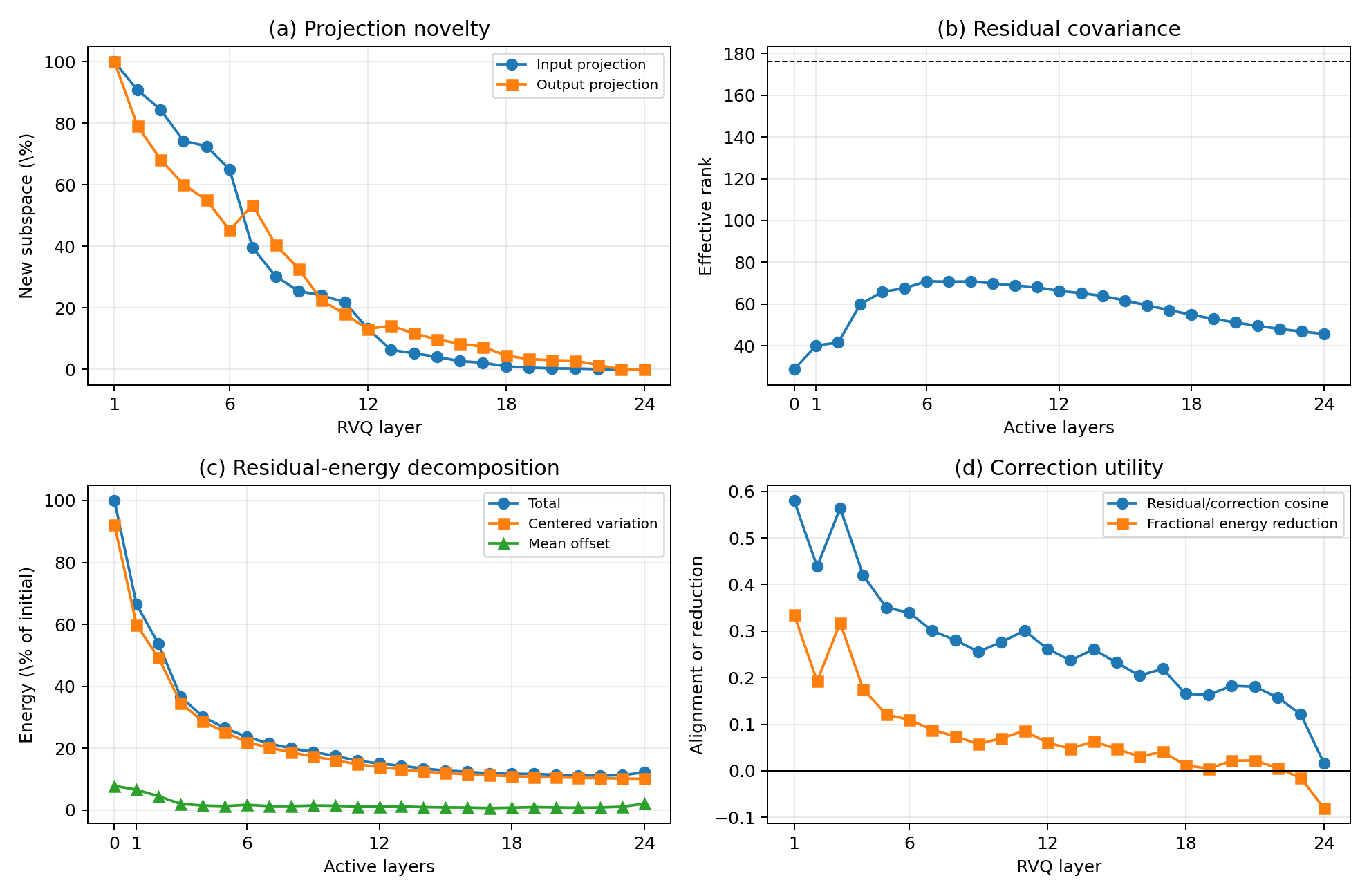}
  \caption{Published Track~1 RVQ geometry and residual evolution. Projection
  novelty measures the fraction of each layer's subspace outside the preceding
  cumulative span. Residual energy is normalized by encoder-output energy;
  positive fractional reduction in panel (d) means that a layer reduces
  Euclidean residual energy.}
  \label{fig:rvq-residual-analysis}
\end{figure*}

We use the complete Track~1 validation manifest to examine why fully occupied
later codebooks can nevertheless provide diminishing returns. Let $A_l$ and
$B_l$ be the $176\!\rightarrow\!8$ input and $8\!\rightarrow\!176$ output
projections of RVQ layer $l$. The ranks of
$[A_1^{\mathsf T},\ldots,A_N^{\mathsf T}]$ and
$[B_1,\ldots,B_N]$ describe how many latent-space directions the first $N$
layers can collectively read and write. Exact cumulative projection rank alone is
insufficient because nearly dependent directions can increase numerical rank
while adding little practical capacity. We therefore calculate the fraction
of each layer's projection subspace that lies outside the preceding span:
\begin{equation}
  \eta_l =
  \frac{\lVert (I-P_{l-1})U_l\rVert_F^2}{\lVert U_l\rVert_F^2},
  \label{eq:projection-novelty}
\end{equation}
where $U_l$ is an orthonormal basis for the current subspace and $P_{l-1}$
projects onto the cumulative preceding span. Input and output ranks reach the
theoretical maximum at layer~22, but novelty declines earlier. At layers 12,
18, and 22 it is 13.2\%, 0.96\%, and 0.09\% for input projections and 13.1\%,
4.52\%, and 1.42\% for output projections. Layers 23 and 24 cannot add a new
algebraic direction, although they can refine directions already covered;
Figure~\ref{fig:rvq-residual-analysis}(a) shows the complete progression.

For each residual we also eigendecompose its centered covariance. If $p_j$ is
covariance eigenvalue $j$ divided by the eigenvalue sum, the residual-data
effective rank is
\begin{equation}
  r_{\mathrm{eff}}=\exp\!\left(-\sum_j p_j\log p_j\right),
  \label{eq:residual-effective-rank}
\end{equation}
following Roy and Vetterli~\cite{effectiverank}. This quantity measures the 
dimensionality of the \emph{residual data}, not the
rank of the learned projection matrices; its maximum is 176 for an isotropic
residual. Because the covariance eigenvalues are normalized to form $p_j$,
this measure is scale-invariant and must be read jointly with residual energy.
Panel~(b) shows that effective rank rises from 28.6 at the encoder output to
70.9 after six layers, then falls to 66.3, 48.0, and 45.6 after 
layers 12, 22, and 24. Meanwhile, panel~(c) shows that centered residual 
energy falls to 21.92\% of its initial value after layer~6
and continues to 10.29\% and 10.12\% after layers 22 and 24. Later layers
therefore continue removing residual variation, but not uniformly: some
directions are reduced more quickly, leaving a smaller error concentrated in
a persistent subset of latent directions.

Let $r_l(t)$ be the residual presented to layer $l$ and $c_l(t)$ its
reconstructed correction, so that
$r_{l+1}(t)=r_l(t)-c_l(t)$. Their energy-weighted alignment is
\begin{equation}
  \rho_l =
  \frac{\mathbb{E}\langle r_l,c_l\rangle}
       {\sqrt{\mathbb{E}\lVert r_l\rVert_2^2\,
              \mathbb{E}\lVert c_l\rVert_2^2}}.
  \label{eq:residual-correction-alignment}
\end{equation}
The fractional reduction in expected Euclidean residual energy plotted in
Figure~\ref{fig:rvq-residual-analysis}(d) is
\begin{equation}
  \Delta_l^{(E)} =
  \frac{
    \mathbb{E}\lVert r_l\rVert_2^2
    - \mathbb{E}\lVert r_{l+1}\rVert_2^2
  }{
    \mathbb{E}\lVert r_l\rVert_2^2
  }
  =
  \frac{
    2\mathbb{E}\langle r_l,c_l\rangle
    - \mathbb{E}\lVert c_l\rVert_2^2
  }{
    \mathbb{E}\lVert r_l\rVert_2^2
  }.
  \label{eq:fractional-residual-reduction}
\end{equation}
A positive value means that the layer reduces the Euclidean residual energy,
whereas a negative value means that the residual energy increases.

Alignment declines from 0.580 in layer~1 to 0.339, 0.262, and 0.157 in layers
6, 12, and 22; the corresponding residual-energy reductions are 33.54\%,
10.96\%, 6.03\%, and 0.56\%. The final corrections no longer reduce the
176-dimensional Euclidean residual energy, see Figure~\ref{fig:rvq-residual-analysis}(d).

The measurements show that complete codebook occupancy can coexist with
shrinking projection novelty and weakening alignment. They remain diagnostic,
not a quality ranking. Commitment and codebook losses operate after each
$176\!\rightarrow\!8$ projection, while waveform-domain objectives act after
the projected corrections pass through the nonlinear decoder. The
176-dimensional residual norm is not directly optimized, and the decoder is
not equally sensitive to every latent direction. This is why the main text
uses decoder-aware interventions to assess decoded utility.

\section{Supplementary Implicit-Bitrate Analysis}
\label{app:implicit-bitrate}

\begin{figure*}[!t]
  \centering
  \includegraphics[width=0.98\textwidth]{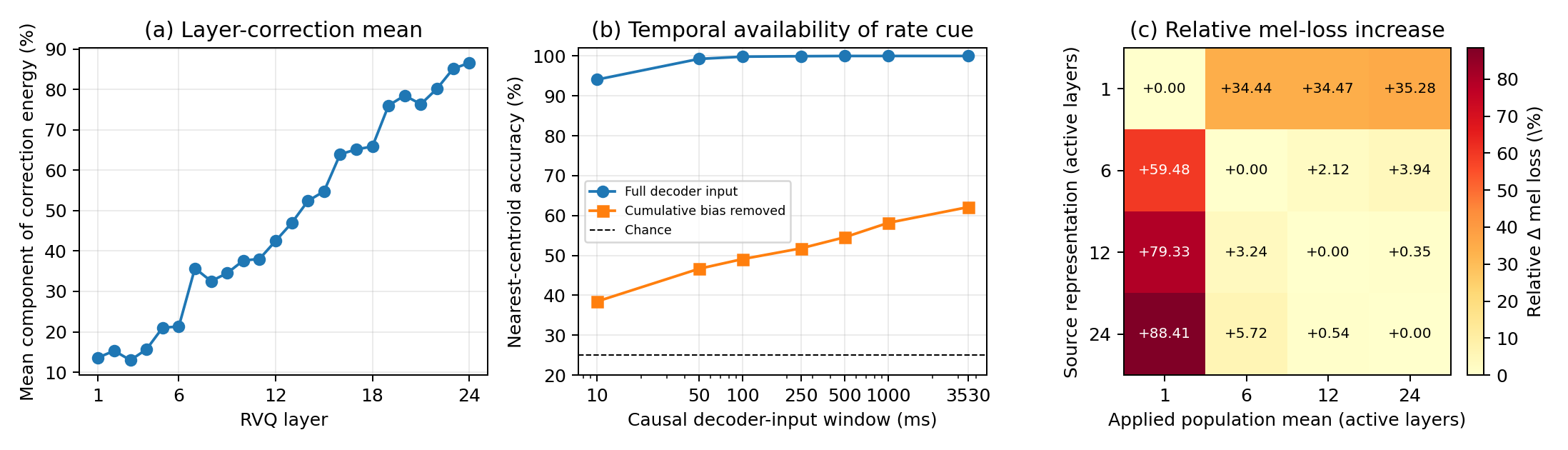}
  \caption{Implicit bitrate conditioning in the published Track~1 decoder.
  Panel (a) reports the fraction of each layer's mean-square correction energy
  contained in its pooled mean. Panel (b) gives leave-one-utterance-out
  nearest-centroid accuracy for classifying the active-layer count from a
  causal average of the decoder input, before and after subtracting the
  cumulative output-projection bias. Panel (c) reports the mean mel-loss
  increase caused by replacing the source-rate population mean with another
  rate's mean, expressed relative to the unmodified loss at the source rate.}
  \label{fig:implicit-bitrate-conditioning}
\end{figure*}

The shared decoder receives no explicit bitrate identifier, but its input
for utterance $u$ depends on the active-layer count $N$:
\begin{equation}
  z_{u,N}(t)=\sum_{l=1}^{N}\left(B_l e_{k_{u,l}(t)}+b_l\right),
  \label{eq:decoder-rate-input}
\end{equation}
where $B_l$, $e_{k_{u,l}(t)}$, and $b_l$ are the output-projection matrix,
selected codeword, and output-projection bias of layer $l$. The cumulative
bias $\beta_N=\sum_{l=1}^{N}b_l$ is therefore one possible cue to how many
layers are active. We analyze the native counts $N\in\{1,6,12,24\}$ on the
same 440 utterances used for the decoder-aware analysis.

The contribution added by layer $l$ to the decoder input is its
176-dimensional \emph{correction}
\begin{equation}
  c_{u,l}(t)=B_l e_{k_{u,l}(t)}+b_l.
  \label{eq:layer-correction}
\end{equation}
Let $\bar{c}_l=\mathbb{E}_{u,t}[c_{u,l}(t)]$ denote its mean over all analyzed
speech-active frames. We measure the fraction of its mean-square energy carried
by this constant component as
\begin{equation}
  \gamma_l=
  \frac{\lVert\bar{c}_l\rVert_2^2}
       {\mathbb{E}_{u,t}\lVert c_{u,l}(t)\rVert_2^2}.
  \label{eq:pooled-mean-fraction}
\end{equation}
Note that the denominator separates into the numerator plus
$\mathbb{E}_{u,t}\lVert c_{u,l}(t)-\bar{c}_l\rVert_2^2$, so $\gamma_l$ is the
fraction carried by the pooled mean rather than by frame- and
utterance-dependent variation. It is 13.6\%, 21.3\%, 42.5\%, and 86.6\% at
layers 1, 6, 12, and 24, respectively
[Figure~\ref{fig:implicit-bitrate-conditioning}(a)]. The pooled mean contains
both the mean codeword-dependent contribution and $b_l$; it is not the bias
alone.

A leave-one-utterance-out nearest-centroid probe next classifies which of the
four active-layer counts produced a causal average of the decoder input; chance
accuracy is 25\%. One 10-ms frame gives 94.1\% accuracy, five frames (50~ms)
give 99.3\%, and 50 frames (500~ms) give 100\%. Accuracy remains 100\% at
3,530~ms, but falls to 62.1\% after subtracting the known cumulative bias
[Figure~\ref{fig:implicit-bitrate-conditioning}(b)]. The rate-associated cue is
therefore available almost immediately, and the bias is its strongest but not
its only source.

Recoverability does not establish decoder use. For held-out utterance $u$ we
therefore replace the leave-one-out source population mean with that of a
different active-layer count:
\begin{equation}
 \widetilde{z}_{u,N\rightarrow M}(t)=z_{u,N}(t)
 -\mu_N^{(-u)}+\mu_M^{(-u)}.
 \label{eq:rate-mean-swap}
\end{equation}
Here $\mu_N^{(-u)}$ is estimated from all utterances except $u$, so the
intervention preserves the utterance's time-varying deviations around its
source centroid and replaces only the rate-associated population mean. If
that mean were merely recoverable but unused by the decoder, the source-rate
mean would have no reason to be preferable. Instead, it gives the lowest mel
loss among the four candidate means in 97.3\% of the 1,760
utterance--source cases. Relative to the unmodified loss at each source rate,
swapping between the 12- and 24-layer means raises mel loss by only
0.35--0.54\%; swaps involving 6 layers and either 12 or 24 layers raise it by
2.1--5.7\%; and swaps between one layer and a higher-rate representation raise
it by 34--88\% [Figure~\ref{fig:implicit-bitrate-conditioning}(c)]. The shared 
decoder thus receives and uses a rate-associated displacement, with
cumulative projection biases providing a major pathway, but is substantially 
less sensitive to mean displacement between the two highest operating rates 
than between the one-layer and higher-rate representations.


\begin{thebibliography}{99}

\bibitem{lrac2025challenge}
K. Wojcicki, Y. Z. Isik, L. Lechler, M. Yesilbursa, I. Bali\'{c}, W. Mack,
\emph{et al.},
``Low-Resource Audio Codec (LRAC): 2025 Challenge Description,''
in \emph{Proc. IEEE Int. Conf. Acoustics, Speech and Signal Processing
(ICASSP)}, Barcelona, Spain, 2026,
doi: 10.1109/ICASSP55912.2026.11462376.

\bibitem{lrac2025baseline}
Y. Z. Isik and R. \L{}aganowski,
``Baseline Systems for the 2025 Low-Resource Audio Codec Challenge,'' 2025.
[Online]. Available:
\url{https://crowdsourcing.cisco.com/lrac-challenge/2025/assets/files/2025_lrac_challenge_technical_system_report_track1_and_track2_baselines.pdf}.
[Accessed: Nov. 12, 2026].

\bibitem{lracdatarepo}
Cisco Systems, Inc., ``LRAC 2026 Data Preparation,'' 2026.
[Online]. Available: \url{https://github.com/cisco-open/lrac_data_generation}.
[Accessed: Nov. 12, 2026].

\bibitem{lrac2025code}
Cisco Systems, Inc., ``LRAC 2025 ESPnet Baseline Recipe,'' 2025.
[Online]. Available:
\url{https://github.com/cisco-open/espnet/tree/master/egs2/lrac}.
[Accessed: Nov. 12, 2026].

\bibitem{lrac2025results}
Cisco Systems, Inc., ``2025 LRAC Challenge Results,'' 2025.
[Online]. Available:
\url{https://crowdsourcing.cisco.com/lrac-challenge/2025/results}.
[Accessed: Nov. 12, 2026].

\bibitem{lrac2026rules}
Cisco Systems, Inc., ``LRAC 2.0 Official Rules,'' 2026.
[Online]. Available:
\url{https://crowdsourcing.cisco.com/lrac-challenge/2026/rules}.
[Accessed: Nov. 12, 2026].

\bibitem{bandwidthpenalty}
Cisco Systems, Inc., ``Track 2 Memory-Bandwidth Penalty,'' 2026.
[Online]. Available:
\url{https://crowdsourcing.cisco.com/lrac-challenge/2026/evaluation/memory-bandwidth-penalty/}.
[Accessed: Nov. 12, 2026].

\bibitem{lrac2026datasets}
Cisco Systems, Inc., ``LRAC 2.0 Datasets,'' 2026.
[Online]. Available:
\url{https://crowdsourcing.cisco.com/lrac-challenge/2026/datasets}.
[Accessed: Nov. 12, 2026].

\bibitem{vocodec}
L. Yang, R. Hu, Y. Xu, and J. Lu,
``VoCodec: An Efficient Lightweight Low-Bitrate Speech Codec,''
in \emph{Proc. IEEE Int. Conf. Acoustics, Speech and Signal Processing
(ICASSP)}, Barcelona, Spain, 2026, pp. 21982--21986,
doi: 10.1109/ICASSP55912.2026.11464230.

\bibitem{libritts}
H. Zen, V. Dang, R. Clark, Y. Zhang, R. J. Weiss, Y. Jia, \emph{et al.},
``LibriTTS: A Corpus Derived from LibriSpeech for Text-to-Speech,''
in \emph{Proc. Interspeech}, 2019, pp. 1526--1530.

\bibitem{vctk}
J. Yamagishi, C. Veaux, and K. MacDonald,
``CSTR VCTK Corpus: English Multi-Speaker Corpus for CSTR Voice Cloning
Toolkit,'' version 0.92, 2019.

\bibitem{ears}
J. Richter, Y.-C. Wu, S. Krenn, S. Welker, B. Lay, S. Watanabe,
\emph{et al.}, ``EARS: An Anechoic Fullband Speech Dataset Benchmarked for
Speech Enhancement and Dereverberation,'' in \emph{Proc. Interspeech}, 2024,
pp. 4873--4877.

\bibitem{dns5}
H. Dubey, A. Aazami, V. Gopal, B. Naderi, S. Braun, R. Cutler,
\emph{et al.}, ``ICASSP 2023 Deep Noise Suppression Challenge,''
\emph{IEEE Open J. Signal Process.}, vol. 5, pp. 725--737, 2024,
doi: 10.1109/OJSP.2024.3378602.

\bibitem{mls}
V. Pratap, Q. Xu, A. Sriram, G. Synnaeve, and R. Collobert,
``MLS: A Large-Scale Multilingual Dataset for Speech Research,''
in \emph{Proc. Interspeech}, 2020, pp. 2757--2761.

\bibitem{globe}
W. Wang, Y. Song, and S. Jha, ``GLOBE: A High-Quality English Corpus with
Global Accents for Zero-Shot Speaker Adaptive Text-to-Speech,''
\emph{arXiv preprint arXiv:2406.14875}, 2024.

\bibitem{commonvoice}
R. Ardila, M. Branson, K. Davis, M. Henretty, M. Kohler, J. Meyer,
\emph{et al.}, ``Common Voice: A Massively-Multilingual Speech Corpus,''
in \emph{Proc. Language Resources and Evaluation Conf. (LREC)}, 2020,
pp. 4218--4222.

\bibitem{aishell3}
Y. Shi, H. Bu, X. Xu, S. Zhang, and M. Li,
``AISHELL-3: A Multi-Speaker Mandarin TTS Corpus and the Baselines,''
in \emph{Proc. Interspeech}, 2021, pp. 2756--2760.

\bibitem{wham}
G. Wichern, J. Antognini, M. Flynn, L. R. Zhu, E. McQuinn, D. Crow,
\emph{et al.}, ``WHAM!: Extending Speech Separation to Noisy Environments,''
in \emph{Proc. Interspeech}, 2019, pp. 1368--1372,
doi: 10.21437/Interspeech.2019-2821.

\bibitem{fsd50k}
E. Fonseca, X. Favory, J. Pons, F. Font, and X. Serra,
``FSD50K: An Open Dataset of Human-Labeled Sound Events,''
\emph{IEEE/ACM Trans. Audio, Speech, Lang. Process.}, vol. 30,
pp. 829--852, 2022.

\bibitem{fma}
M. Defferrard, K. Benzi, P. Vandergheynst, and X. Bresson,
``FMA: A Dataset for Music Analysis,'' in \emph{Proc. Int. Soc. Music
Information Retrieval Conf. (ISMIR)}, 2017, pp. 316--323.

\bibitem{motus}
G. G\"{o}tz, S. J. Schlecht, and V. Pulkki,
``A Dataset of Higher-Order Ambisonic Room Impulse Responses and 3D Models
Measured in a Room with Varying Furniture,'' in \emph{Proc. Int. Conf.
Immersive and 3D Audio (I3DA)}, 2021.

\bibitem{openslr28}
T. Ko, V. Peddinti, D. Povey, M. L. Seltzer, and S. Khudanpur,
``A Study on Data Augmentation of Reverberant Speech for Robust Speech
Recognition,'' in \emph{Proc. IEEE Int. Conf. Acoustics, Speech and Signal
Processing (ICASSP)}, 2017, pp. 5220--5224.

\bibitem{espnet}
S. Watanabe, T. Hori, S. Karita, T. Hayashi, J. Nishitoba, Y. Unno,
\emph{et al.}, ``ESPnet: End-to-End Speech Processing Toolkit,''
in \emph{Proc. Interspeech}, 2018, pp. 2207--2211.

\bibitem{vocos}
H. Siuzdak, ``Vocos: Closing the Gap Between Time-Domain and Fourier-Based
Neural Vocoders for High-Quality Audio Synthesis,'' in
\emph{Proc. Int. Conf. Learning Representations (ICLR)}, 2024.

\bibitem{convnext}
Z. Liu, H. Mao, C.-Y. Wu, C. Feichtenhofer, T. Darrell, and S. Xie,
``A ConvNet for the 2020s,'' in \emph{Proc. IEEE/CVF Conf. Computer Vision
and Pattern Recognition (CVPR)}, 2022, pp. 11976--11986.

\bibitem{rope}
J. Su, M. Ahmed, Y. Lu, S. Pan, W. Bo, and Y. Liu,
``RoFormer: Enhanced Transformer with Rotary Position Embedding,''
\emph{Neurocomputing}, vol. 568, Art. no. 127063, 2024,
doi: 10.1016/j.neucom.2023.127063.

\bibitem{dac}
R. Kumar, P. Seetharaman, A. Luebs, I. Kumar, and K. Kumar,
``High-Fidelity Audio Compression with Improved RVQGAN,'' in
\emph{Advances in Neural Information Processing Systems}, vol. 36, 2023,
doi: 10.52202/075280-1214.

\bibitem{soundstream}
N. Zeghidour, A. Luebs, A. Omran, J. Skoglund, and M. Tagliasacchi,
``SoundStream: An End-to-End Neural Audio Codec,''
\emph{IEEE/ACM Trans. Audio, Speech, Lang. Process.}, vol. 30,
pp. 495--507, 2022, doi: 10.1109/TASLP.2021.3129994.

\bibitem{vqvae}
A. van den Oord, O. Vinyals, and K. Kavukcuoglu,
``Neural Discrete Representation Learning,'' in \emph{Advances in Neural
Information Processing Systems}, vol. 30, 2017.

\bibitem{encodec}
A. D\'{e}fossez, J. Copet, G. Synnaeve, and Y. Adi,
``High Fidelity Neural Audio Compression,''
\emph{Trans. Machine Learning Research}, 2023.

\bibitem{lsgan}
X. Mao, Q. Li, H. Xie, R. Y. K. Lau, Z. Wang, and S. P. Smolley,
``Least Squares Generative Adversarial Networks,'' in \emph{Proc. IEEE Int.
Conf. Computer Vision (ICCV)}, 2017, pp. 2794--2802.

\bibitem{melgan}
K. Kumar, R. Kumar, T. de Boissi\`{e}re, L. Gestin, W. Z. Teoh, J. Sotelo,
\emph{et al.}, ``MelGAN: Generative Adversarial Networks for Conditional
Waveform Synthesis,'' in \emph{Advances in Neural Information Processing
Systems}, vol. 32, 2019.

\bibitem{hifigan}
J. Kong, J. Kim, and J. Bae, ``HiFi-GAN: Generative Adversarial Networks for
Efficient and High Fidelity Speech Synthesis,'' in \emph{Advances in Neural
Information Processing Systems}, vol. 33, pp. 17022--17033, 2020.

\bibitem{adamw}
I. Loshchilov and F. Hutter, ``Decoupled Weight Decay Regularization,''
in \emph{Proc. Int. Conf. Learning Representations (ICLR)}, 2019.

\bibitem{sgdr}
I. Loshchilov and F. Hutter, ``SGDR: Stochastic Gradient Descent with Warm
Restarts,'' in \emph{Proc. Int. Conf. Learning Representations (ICLR)}, 2017.

\bibitem{lrac2repo}
Cisco Systems, Inc., ``LRAC 2.0 ESPnet Baseline Recipe and Checkpoints,'' 2026.
[Online]. Available:
\url{https://github.com/cisco-open/espnet/tree/edition/2026/egs2/lrac2}.
[Accessed: Nov. 12, 2026].

\bibitem{track1sheet}
Cisco Systems, Inc., ``LRAC 2.0 Track 1 VoCodec Analytical Model-Design
Sheet,'' 2026. [Online]. Available:
\url{https://github.com/cisco-open/espnet/blob/edition/2026/egs2/lrac2/track1/LRAC2-Track1-VoCodec-Model-Design-Sheet.xlsx?raw=1}.
[Accessed: Nov. 12, 2026].

\bibitem{track2sheet}
Cisco Systems, Inc., ``LRAC 2.0 Track 2 VoCodec Analytical Model-Design
Sheet,'' 2026. [Online]. Available:
\url{https://github.com/cisco-open/espnet/blob/edition/2026/egs2/lrac2/track2/LRAC2-Track2-VoCodec-Model-Design-Sheet.xlsx?raw=1}.
[Accessed: Nov. 12, 2026].

\bibitem{versa}
J. Shi, H.-J. Shim, J. Tian, S. Arora, H. Wu, D. Petermann, \emph{et al.},
``VERSA: A Versatile Evaluation Toolkit for Speech, Audio, and Music,''
in \emph{Proc. NAACL System Demonstrations}, 2025, pp. 191--209,
doi: 10.18653/v1/2025.naacl-demo.19.

\bibitem{pesq}
A. W. Rix, J. G. Beerends, M. P. Hollier, and A. P. Hekstra,
``Perceptual Evaluation of Speech Quality (PESQ)---A New Method for Speech
Quality Assessment of Telephone Networks and Codecs,'' in
\emph{Proc. IEEE Int. Conf. Acoustics, Speech and Signal Processing
(ICASSP)}, 2001, pp. 749--752.

\bibitem{scoreq}
A. Ragano, J. Skoglund, and A. Hines,
``SCOREQ: Speech Quality Assessment with Contrastive Regression,''
in \emph{Advances in Neural Information Processing Systems}, vol. 37,
pp. 105702--105729, 2024.

\bibitem{utmos}
T. Saeki, D. Xin, W. Nakata, T. Koriyama, S. Takamichi, and H. Saruwatari,
``UTMOS: UTokyo-SaruLab System for VoiceMOS Challenge 2022,''
in \emph{Proc. Interspeech}, 2022, pp. 4521--4525.

\bibitem{sheet}
W.-C. Huang, E. Cooper, and T. Toda,
``SHEET: A Multi-Purpose Open-Source Speech Human Evaluation Estimation
Toolkit,'' in \emph{Proc. Interspeech}, 2025, pp. 2355--2359.

\bibitem{audiobox}
A. Tjandra, Y.-C. Wu, B. Guo, J. Hoffman, B. Ellis, A. Vyas,
\emph{et al.}, ``Meta Audiobox Aesthetics: Unified Automatic Quality
Assessment for Speech, Music, and Sound,''
\emph{arXiv preprint arXiv:2502.05139}, 2025.

\bibitem{lracmetrics}
W. Mack, N. Topaloglu, L. Lechler, I. Bali\'{c}, A. Craciun, M. Yesilbursa,
\emph{et al.}, ``Assessing Speech Quality Metrics for Evaluation of Neural
Audio Codecs Under Clean Speech Conditions,'' in \emph{Proc. IEEE Int. Conf.
Acoustics, Speech and Signal Processing (ICASSP)}, Barcelona, Spain, 2026.

\bibitem{mushra1s}
L. Lechler and I. Bali\'{c}, ``MUSHRA-1S: A Scalable and Sensitive Test
Approach for Evaluating Top-Tier Speech Processing Systems,'' in
\emph{Proc. IEEE Int. Conf. Acoustics, Speech and Signal Processing
(ICASSP)}, Barcelona, Spain, 2026.

\bibitem{p800}
International Telecommunication Union,
``Methods for Subjective Determination of Transmission Quality,''
ITU-T Recommendation P.800, Aug. 1996.

\bibitem{drt}
L. Lechler and K. Wojcicki, ``Crowdsourced Multilingual Speech
Intelligibility Testing,'' in \emph{Proc. IEEE Int. Conf. Acoustics, Speech
and Signal Processing (ICASSP)}, Seoul, Republic of Korea, 2024,
pp. 1441--1445.

\bibitem{p56}
International Telecommunication Union,
``Objective Measurement of Active Speech Level,''
ITU-T Recommendation P.56, July 2026.

\bibitem{effectiverank}
O. Roy and M. Vetterli, ``The Effective Rank: A Measure of Effective
Dimensionality,'' in \emph{Proc. European Signal Processing Conf. (EUSIPCO)},
2007, pp. 606--610.

\end{thebibliography}
\end{document}